\documentclass[a4paper,11pt]{article}
\usepackage{jheppub} 
\usepackage{lineno}
\newcommand{\bea}{\begin{eqnarray}}
\newcommand{\beq}{\begin{equation}}

\newcommand{\eea}{\end{eqnarray}}
\newcommand{\eeq}{\end{equation}}

\newcommand{\F}{\mathcal F}
\newcommand{\G}{\mathcal G}
\newcommand{\Ls}{\mathcal L}
\newcommand{\td}{\tilde}
\newcommand{\dd}{\mathrm d}
\usepackage{amsmath}
\usepackage{amsfonts}
\usepackage{amssymb}
\usepackage{bm}       
\usepackage[usenames,dvipsnames]{color}
\usepackage{comment}
\usepackage{dcolumn}  
\usepackage{epsfig}
\usepackage{graphics}
\usepackage{graphicx} 
\usepackage{lipsum}
\usepackage[rightcaption]{sidecap}
\usepackage{soul}
\usepackage[normalem]{ulem}
\usepackage{cancel}

\usepackage{placeins} 
\usepackage{psfrag}
\usepackage{times}
\usepackage[varg]{txfonts}
\usepackage{xcolor}
\usepackage{xspace}
\graphicspath{%
    {converted_graphics/}
    {/}
}

\begin{document}

\title{Massive photon propagator for Generalised Electromagnetism in cosmological spaces}

\author[a,b,c]{Abedennour Dib,}
\emailAdd{abedennour.dib@cnrs-orleans.fr}

\affiliation[a]{Laboratoire de Physique et Chimie de l'Environnement et de l'Espace (LPC2E) UMR 7328, Centre National de la Recherche Scientifique (CNRS), Universit\'e d'Orl\'eans (UO) Centre National d'\'Etudes Spatiales (CNES), 3A Avenue de la Recherche Scientifique, 45071 Orl\'eans, France
}
\affiliation[b]{Observatoire des Sciences de l'Univers en region Centre (OSUC) UMS 3116
 Universit\'e d'Orl\'eans (UO), Centre National de la Recherche Scientifique (CNRS), Observatoire de Paris (OP), Universit\'e Paris Sciences \& Lettres (PSL), 1A rue de la F\'{e}rollerie, 45071 Orl\'{e}ans, France}
\affiliation[c]{D\'epartement de Physique, Unit\'e de Formation et Recherche Sciences et Techniques, Universit\'e d'Orl\'eans Rue de Chartres, 45100 Orl\'{e}ans, France}

\author[d,e]{Yusuf Emre Deniz,}
\emailAdd{ yusuf.deniz@std.bogazici.edu.tr}

\affiliation[d]{
Institute for Theoretical Physics,
Spinoza Institute \& EMME $\Phi$,
Utrecht University,
Postbus 80.195, 3508 TD Utrecht, The Netherlands
}
\affiliation[e]{Department of Physics, Boğaziçi University, 34342 Bebek, Istanbul, Türkiye}

\author[d]{and Tomislav Prokopec}
\emailAdd{T.Prokopec@uu.nl}

\date{\today}

\abstract{

We study a generalised theory of electromagnetism (GEM) in an expanding universe. We quantise the theory and construct the photon propagator at leading adiabatic order in general expanding spacetimes. Unlike the de Broglie–Proca theory, in which the massive photon carries three dynamical degrees of freedom, the GEM propagator acquires a mass, but retains the two dynamical degrees of freedom of the massless photon.
A second important distinction concerns the coupling of the photon mass to the cosmological expansion. In the conformal Weyl frame, the de Broglie–Proca propagator exhibits an effective mass proportional to the scale factor. In GEM, by contrast, the mass is generated by a longitudinal vector field that does not couple to the expansion in the Weyl frame.
To investigate the quantum backreaction on the gravitational background, we compute the one-loop energy-momentum tensor. We find that both the vacuum and thermal contributions of GEM photons scale as radiation. This contrasts with the de Broglie–Proca theory, in which the vacuum contribution scales as a cosmological constant, while the thermal contribution approaches radiation-like scaling in the high-temperature limit.

}

                              
\maketitle

\section{Introduction}
\label{Introduction}

Generalised Non-Linear Electrodynamics (GNLED), hereafter referred to as GEM, is an emerging framework 
in which background vector fields influence the propagation of photons~\cite{SpallicciEtAl-2024,DibEtAl-2025}. It has been shown~\cite{DibEtAl-2026} that, when the background field is non-constant, the theory exhibits massive poles while retaining only two dynamical degrees of freedom \footnote{Massive transverse electromagnetic waves have also been investigated in the context of infrared Lorentz-violating electrodynamics \cite{Dvali:2005nt}.}. Although the dynamical generation of a photon mass has previously been studied in the context of inflationary scalar electrodynamics~\cite{ProkopecEtAl-2002,Prokopec:2002uw,Prokopec:2003tm,Prokopec:2007ak}, the preservation of the two physical degrees of freedom in GEM raises questions about the extent to which its massive behaviour can be understood by analogy with conventional massive electrodynamics.

This distinction is of particular interest in cosmology, 
given recent developments in the study of massive vector fields as dark matter candidates~\cite{GrahamEtAl-2015,OzsoyEtAl-2023,LysenkoEtAl-2025}, as well as proposals to account for accelerated expansion within the framework of non-linear electrodynamics~\cite{NovelloEtAl-2003,MalafarinaEtAl-2025}. These results motivate a closer examination of the mass-generation mechanism in GEM and its possible cosmological implications.
In particular, the coexistence of massive poles and two physical degrees of freedom raises the question of whether the massive behaviour of electromagnetic fluctuations is reflected not only in their propagation but also in their quantum gravitational backreaction, as encoded in the one-loop energy-momentum tensor. Studying this tensor may clarify whether GEM photons could behave as dark matter candidates or contribute significantly to the cosmological energy budget, and, if so, what form this contribution takes.

The dynamics of photons in cosmological spacetimes has attracted considerable attention. Exact results for the photon propagator have been obtained in accelerating spacetimes~\cite{Glavan-2022,DomazetEtAl-2024,Glavan-2025}, as well as in de Sitter space, where the propagator is known in the exact Lorenz gauge~\cite{Tsamis:2006gj}, the unitary gauge~\cite{Glavan:2020zne}, and general covariant gauges~\cite{Glavan:2022nrd,Glavan:2022dwb}.

In this work, we employ a leading-order adiabatic expansion to derive the GEM photon propagator in a general expanding spacetime, and we compute the corresponding one-loop energy-momentum tensor, including both vacuum and thermal contributions. The analysis is carried out in general covariant gauges, with the ghost contribution included to ensure that the resulting energy-momentum tensor is gauge independent. Finally, we compare our results with those of de Broglie-Proca massive electrodynamics~\cite{deBroglie-1934,Proca-1936}.

\section{The propagator}
\label{The propagator}

\noindent
{\bf Quadratic action.}
In this section we will briefly rederive some results exposed in \cite{DibEtAl-2026}. Starting from a generic action
\begin{equation}
S_{\rm GEM}=\int {\rm d}^D x\,\sqrt{-g}\,\mathcal L(\mathcal F,\mathcal G)~,
\label{action GEM}
\end{equation}
where $\mathcal F = -\frac14 g^{\mu\rho}g^{\nu\sigma}F_{\mu\nu}F_{\rho\sigma}$
is the kinetic term and $\mathcal G = -\frac{1}{4} g^{\mu\rho}g^{\nu\sigma}\bigl({}^*F_{\mu\nu}\bigr)F_{\rho\sigma}$,
where ${}^*F_{\mu\nu}\equiv\frac12 {\epsilon_{\mu\nu}}^{\rho\sigma}F_{\rho\sigma}$.~\footnote{There is no unique way of generalizing the parity-violating term $\mathcal G$ to $D$ dimensions, because the Hodge dual, ${}^*F^{\mu_1\cdots \mu_{D-2}} = \frac12 \epsilon^{\mu_1\cdots \mu_D} F_{\mu_{D-1}\mu_D}$, has $D\!-\!2$ indices and therefore cannot be contracted with $F_{\mu\nu}$ to form a scalar that is bilinear in ${}^*F$ and $F$ unless $D=4$.
}
This action can be split into a background and perturbation as,
%
$A_\mu \rightarrow A_\mu+a_\mu$.
%
The action~(\ref{action GEM}) is then expanded as,
\begin{equation}
S_{\rm GEM}[A_\alpha+a_\alpha]
=
S_{\rm GEM}[A_\alpha]
+
S_{\rm GEM}^{(1)}[A_\alpha,a_\alpha]
+
S_{\rm GEM}^{(2)}[A_\alpha,a_\alpha]
+\cdots .
\end{equation}
The linear term has the form,
\begin{equation}
S_{\rm GEM}^{(1)}
=
-\int {\rm d}^D x\,\sqrt{-g}\,
J^\mu a_\mu,
\end{equation}
where the current is,
\begin{eqnarray}
J^\mu(x)
=
-\frac{1}{\sqrt{-g}}
\frac{\delta S_{\rm GEM}}{\delta a_\mu(x)}\bigg|_{A_\rho}
&\!\!=\!&  \frac{1}{\sqrt{-g}}\partial_\nu\left[\sqrt{-g}g^{\mu\rho}g^{\nu\sigma}
              \bigl(\Ls_\F F_{\rho\sigma}+\Ls_\G({}^*F_{\rho\sigma})\bigr)\right]
\nonumber\\
&\!\!=\!&
   \,\nabla_\nu\left[\Ls_\F F^{\mu\nu}\right]+\left[\partial_\nu\Ls_\G\right]({}^*F^{\mu\nu})
\,,
\end{eqnarray}
where $\Ls_\F=\partial\Ls/\partial\F$, $\Ls_\G=\partial\Ls/\partial\G$,
$F_{\mu\nu}=\partial_\mu A_\nu - \partial_\nu A_\mu$ is the background field strength and $*$ denotes the Hodge dual. If the background field satisfies the background equations of motion,
$\nabla_\nu\left[\Ls_\F F^{\mu\nu}\right]+\left[\partial_\nu\Ls_\G\right]({}^*F^{\mu\nu})=0$, 
which is the case when the backreaction from the perturbation $a_\mu$ is negligible, 
the current $J^\mu(x)=0$, which is what we assume in this paper.

The quadratic action for the photon fluctuation $a_\mu$ can then be written as,
\begin{equation}
S_{\rm GEM}^{(2)}
=
\frac12
\int {\rm d}^D x\,\sqrt{-g}\,
a_\mu D^{\mu\nu}a_\nu,
\end{equation}
where $D^{\mu\nu}$ is the differential operator obtained from the second variation of the action,
\begin{equation}
\mathcal{D}^{\mu\nu}(x;x') =
\frac{1}{\sqrt{-g}\sqrt{-g'}}
\frac{\delta^2 S_{\rm GEM}}
{\delta a_\mu(x)\delta a_\nu(x')}
\bigg|_{A_\rho}
  \equiv D^{\mu\nu}(x)\times\frac{\delta^D(x-x')}{\sqrt{-g}}
\,.
\end{equation}
The covariant perturbation equation is therefore,
%
$D^{\mu\nu}a_\nu= J^\mu \rightarrow 0 $.
%
In this work, we consider photons in an expanding, spatially flat Universe, described in conformal time $\eta$ by the metric,
\begin{equation}
   g_{\mu\nu}=a^2\eta_{\mu\nu}
   \,,\qquad \eta_{\mu\nu} = {\rm diag}[-1,1,1,\cdots,1]
\label{cosmological metric}
\end{equation}
where $\eta_{\mu\nu}$ is the conformal Minkowski metric and $a(\eta)$ is the cosmological scale factor, and we neglect metric perturbations. After performing a Weyl rescaling of the fields,
\begin{equation}
    A_\mu=a^{-\frac{D-4}{2}}\tilde{A}_\mu
    \,,\quad a_\mu=a^{-\frac{D-4}{2}}\tilde{a}_\mu
   \; \Longrightarrow \; 
   f_{\mu\nu}=a^{-\frac{D-4}{2}}\biggl[\td f_{\mu\nu}-\frac{D-4}{2}\mathcal H\left(
\delta^0_\mu \td a_\nu-\delta^0_\nu \td a_\mu\right)\biggr]
\,,\quad
\label{Weyl rescaling: fields}
\end{equation}
such that corrections arising from Weyl-symmetry breaking are suppressed by a factor of $(D-4)\mathcal H$, where $\mathcal H \equiv \partial_\eta\ln a = aH$ is the conformal Hubble parameter and $H$ is the physical Hubble parameter. Keeping the leading terms in an adiabatic expansion in powers of $\mathcal{H}$ we obtain, 
\begin{align}
\!S_{\rm GEM}^{(2)}\bigl[\tilde{A}_\mu,\tilde{a}_\nu,a\bigr]
  = \!\int&\! \dd^D x \,\Bigg\{
\!-   \frac14\Ls_\F \tilde{f}\!\cdot\!\tilde{f}
  \!-\frac14\Ls_\G \bigl({}^* \!\tilde{f}\!\cdot\!\tilde{f}\bigr)
\nonumber\\
& \hskip 0.8cm
+\frac{1}{8a^D}\bigg[\Ls_{\F\F}(\tilde{F}\!\cdot\!\tilde{f})^2
\!+\!\Ls_{\G\G}({}^*\! \tilde{F}\!\cdot\!\tilde{f})^2
\!+\!2\Ls_{\F\G}(\tilde{F}\!\cdot\!\tilde{f})({}^* \!\tilde{F}\!\cdot\!\tilde{f})
  \biggr]
\Bigg\}
\,,
\label{second order action}
\end{align}
where
$\tilde{F}\!\cdot\!\tilde{f}=\eta^{\mu\rho}\eta^{\nu\sigma}\tilde{F}_{\mu\nu}\tilde{f}_{\rho\sigma}$,
{\it etc}. All higher-order terms in the adiabatic expansion, organised in powers of $\mathcal H$, are suppressed by a factor of $(D\!-\!4)$. Consequently, the propagator derived in this paper is exact in four dimensions. Nevertheless, retaining the $\mathcal O(D\!-\!4)$ corrections is important for dimensional regularisation. In particular, when computing the one-loop energy-momentum tensor, vacuum fluctuations give rise to divergent contributions proportional to $1/(D-4)$. As a result, terms of order $(D-4)\mathcal H$, which would otherwise vanish in the four-dimensional limit, can combine with these divergences to yield finite contributions of order $\mathcal H^2$. Such contributions are not captured by the leading-order adiabatic approximation employed here.

As the Universe expands, the terms in the second line of Eq.~(\ref{second order action}) redshift as $a^{-D}$, becoming increasingly suppressed and eventually negligible. The kinetic term in Eq.~(\ref{second order action}) can then be brought into canonical form by the following field redefinition,
\begin{equation}
    \tilde a_\mu =\mathcal{L}_{\mathcal{F}}^{-1/2}a'_\mu 
\,,
\label{introducing a'}
\end{equation}
we obtain,
\begin{equation}
    S_{\rm GEM}^{(2)}=\int\! {\rm d}^Dx\,\biggl\{\frac{1}{2}a'_\mu \left[{}^\mu D'^{\nu}\right]a'_\nu
               \biggr\}~,
\label{quadratic action: leading adiabatic}
\end{equation}
where the kinetic operator 
can be written in manifestly hermitian form as,
\begin{eqnarray}
    \bigl[{}^\mu\mathcal{D}'^{\nu}\bigr]={}&-\Bigl(\eta^{\mu\nu}\eta^{\alpha\beta}-\eta^{\mu\beta}\eta^{\alpha\nu}\Bigr)
   \Bigl(\overleftarrow{\partial}_\alpha-V_\alpha\Bigr)
                   \Bigl(\overrightarrow{\partial}_\beta-V_\beta\Bigr)
     +\,\epsilon^{\mu\nu\rho\alpha}\Bigl(\overleftarrow{\partial}_\alpha  W_\rho
         -  W_\rho\overrightarrow{\partial}_\alpha\Bigr)
\,,
\qquad
\label{kinetic operator D': hermitian}
\end{eqnarray}
with
\begin{equation}
V_\alpha=\frac12 \partial_\alpha \ln \mathcal{L}_{\mathcal F}
~;
\qquad
W_\alpha=\frac{1}{2\mathcal{L}_\mathcal{F}}  
    \partial_\alpha \mathcal{L}_{\mathcal G}~.
\label{definitions of V and W}
\end{equation} 
Note that we dropped the $V_\alpha$ contributions in the parity odd contribution $\propto W_\rho$,
as these contributions cancel each other out. Moreover, such a contribution can be added 
at will, since $a'_\mu\epsilon^{\mu\nu\rho\alpha} W_\rho V_\sigma a'_\nu$ $ = 0$, and therefore has no physical significance. The form of the kinetic operator we shall be using can be obtained by 
integrating by parts the kinetic operator~(\ref{kinetic operator D': hermitian}) 
in Eq.~(\ref{quadratic action: leading adiabatic}),
\begin{align}
  D'^{\mu\nu}={}& \eta^{\mu\nu}\left(\partial^2-V^2\right)
    -\bigl(\partial^\mu-V^\mu\bigr)\bigl(\partial^\nu+V^\nu\bigr)
-\epsilon^{\mu\nu\rho\alpha} W_\rho\bigl(\partial_\alpha\pm V_\alpha\bigr)
      + \mathcal{O}(\partial V)
   \,,
   \qquad
\label{kinetic operator D'}
\end{align}
where we adopted the leading adiabatic approximation regarding the derivatives of the background vector fields $V_\alpha$ and $W_\alpha$, 
\begin{equation}
\partial_\mu V_\nu \rightarrow 0~,\qquad
\partial_\mu W_\nu \simeq 0~,\qquad
\label{adiabatic approximation for V}
\end{equation}
If the background vector field is generated by the expansion of the Universe, one expects 
$\partial_\mu V_\nu \sim \delta_\mu^0 \mathcal{H}V_\nu$. In this case, the approximation in~(\ref{adiabatic approximation for V}) is parametrically of the same order as the leading-order adiabatic approximation employed in deriving~(\ref{quadratic action: leading adiabatic}).

\noindent
{\bf Gauge-fixing.}
To construct the propagator, we begin with the general covariant gauge-fixing action,
\begin{equation}
    S_\xi = -\frac{1}{2\xi}\int\!{\rm d}^Dx\sqrt{-g}\Ls_\F\left(\nabla^\mu a_\mu\right)^2
\label{gauge fixing action} 
\end{equation}
which, in the Weyl frame and at leading adiabatic order  in powers of $\mathcal{H}$,~\footnote{
The following non-covariant gauge-fixing action,
\begin{equation}
S_\xi\bigl[A_\mu,a_\nu\bigr] = -\frac{1}{2\xi}\int\!{\rm d}^Dx \sqrt{-g}\,
      \mathcal{L}_{\mathcal{F}} \left[g^{\mu\nu} (\partial_\mu a_\nu)\right]^2
    \rightarrow -\frac{1}{2\xi}\int\!{\rm d}^Dx \mathcal{L}_{\mathcal{F}}
       \left[\eta^{\mu\nu} \partial_\mu \tilde{a}_\nu 
                    +\frac{D-4}{2}\mathcal{H}\tilde{a}_0\right]^2
\,,\quad
\label{gauge fixing action: noncovariant}  
\end{equation}
is a legitimate gauge fixing. At leading adiabatic order in powers of $\mathcal{H}$ 
the gauge fixing action~(\ref{gauge fixing action: noncovariant}) 
reduces to~(\ref{gauge fixing action 2}).  
} 
takes the form
\begin{equation}
S_\xi\bigl[\tilde A_\mu,\tilde a_\nu\bigr] 
  = -\frac{1}{2\xi}\int\! {\rm d}^Dx\,
      \Ls_\F\left[\eta^{\mu\nu}\partial_\mu \tilde a_\nu\right]^2
\,.
\label{gauge fixing action 2}  
\end{equation}
After the rescaling in~(\ref{introducing a'}), this becomes,
\begin{equation}
S_\xi\bigl[\tilde A_\mu,a'_\nu\bigr] = -\frac{1}{2\xi}\int \!{\rm d}^Dx
       \left[\eta^{\mu\nu}\bigl(\partial_\mu\!-\!V_\mu\bigr) a'_\nu\right]^2
\,.
\label{gauge fixing action 3}  
\end{equation}
Adding the gauge fixing action~(\ref{gauge fixing action 3}) to Eq.~(\ref{quadratic action: leading adiabatic}) defines the total action,
\begin{equation}
S_{\rm tot} = S^{(2)}_{\rm GEM}+S_\xi
\,,
\label{total action}
\end{equation}
whose variation implies the propagator equation,
\begin{equation}
 D_\xi'^{\mu\nu}(x)\,i[_\nu\Delta_\alpha](x;x')
         = i\hbar\ \delta^\mu{}_\alpha\,\delta^D(x\!-\!x')~.
\label{eq:propagator}
\end{equation}
with 
\begin{equation}
 D_\xi'^{\mu\nu}
  =\eta^{\mu\nu}\left(\partial^2\!-\!V^2\right)
    -\left(1-\frac{1}{\xi}\right)\bigl(\partial^\mu\!-\!V^\mu\bigr)\bigl(\partial^\nu\!+\!V^\nu\bigr)
    -\epsilon^{\mu\nu\rho\alpha} W_\rho\bigl(\partial_\alpha\!\pm\! V_\alpha\bigr)
\,,
\label{Kinetic matrix}
\end{equation}
where we have maintained the leading adiabatic terms in powers of $\mathcal{H}$ and in the derivatives of $V_\alpha,W_\alpha$.  Note that the kinetic operator $\mathcal{D}'{}^{\mu\nu}$ is invariant under the transformation $V^\mu\rightarrow -V^\mu$. The propagator in~(\ref{eq:propagator}) is defined as,
\begin{equation}
i[_\nu\Delta_\alpha](x;x') = \bigl\langle T\bigl[\hat a'_\nu(x)\hat a_\alpha'(x')\bigr]\bigr\rangle
\,,\quad
\label{propagator: definition}
\end{equation}
where $T$ denotes the time-ordering operator,~\footnote{In computing the energy-momentum tensor, we will adopt $T^*$-ordering, which is more convenient for this calculation.
}
and $\langle\,\cdot\, \rangle \equiv {\rm Tr}\bigl[\hat \rho(t)\,\cdot\,\bigr]$, where $\hat \rho(t)$
is the density operator. In this work we are primarily interested in cosmological applications, in which the propagator~(\ref{propagator: definition}) can be conveniently split into the vacuum part and thermal part as, 
\begin{equation}
i[{}_\nu\Delta_\alpha](x;x') = i[{}_\nu\Delta{}_\alpha^{\rm v}](x;x')+i[{}_\nu\Delta{}_\alpha^{\rm th}](x;x')
\,.\quad
\label{propagator: vacuum + thermal split}
\end{equation}

\subsection{The parity even propagator}
\label{The parity even propagator}

We begin the construction of the propagator by neglecting the parity-violating term proportional to $W_\alpha$ in Eq.~(\ref{Kinetic matrix}). The structure of the resulting kinetic operator motivates the introduction of longitudinal and transverse projectors defined with respect to the shifted derivatives.
\begin{align}
P^{L}_{\nu\alpha}
&=\frac{\left(\partial_\nu\!-\!V_\nu\right)\left(\partial_\alpha\!+\!V_\alpha\right)}{\partial^2\!-\!V^2}
\,,
\\[3pt]
P^{T}_{\nu\alpha}&=\eta_{\nu\alpha}-P^{L}_{\nu\alpha}
\,.
\label{eq:projectors}
\end{align}
These operators satisfy the standard idempotency relations, $(P^T)^2=P^T$ and $(P^L)^2=P^L$, the orthogonality relation $P^T\cdot P^L=0$, and the completeness relation $P^T+P^L=\mathbb{I}$.
In terms of these projectors, the gauge-fixed kinetic operator~(\ref{Kinetic matrix}) takes a particularly simple form,
\begin{equation}
D_{\xi}'{}^{\mu\nu}\Bigr|_{W=0}
=\bigl(\partial^2\!-\!V^2\bigr)\biggl([P^{T}]^{\mu\nu}+\frac{1}{\xi}[P^{L}]^{\mu\nu}\biggr)
\,.
\label{eq:D_projected}
\end{equation}
This then motivates the following {\it Ansatz},
\begin{equation}
i[_\nu\Delta_{\alpha}]
=P^{T}_{\nu\alpha}\,i\Delta^{T}+P^{L} 
_{\nu\alpha}\,i\Delta^{L}
\,,
\label{prop_decomposition}
\end{equation}
based on which one immediately arrives at,
\begin{eqnarray}
i[_\nu\Delta_\alpha](x;x')
&\!\!=\!\!&\Biggl[\eta_{\nu\alpha}-(1\!-\!\xi) \frac{\left(\partial_\nu\!-\!V_\nu\right)
\left(\partial_\alpha\!+\!V_\alpha\right)}{\partial^2\!-\!V^2}\Biggr]\,\,i\Delta_{\sqrt{V^2}}(x;x')
,
\label{Propagator}
\end{eqnarray}
where $i\Delta_{\sqrt{V^2}}(x;x')$ is the {\it massive scalar propagator} on conformal Minkowski 
space~\cite{BarrosoManchaEtAl-2020}, which can be written as a sum of the vacuum part,
\begin{equation}
\!i\Delta^{\rm v}_{m}(x;x') = \frac{m^{D-2}}{(2\pi)^\frac{D}{2}}
               \frac{K_{\frac{D-2}{2}}\Bigl(m\sqrt{\Delta x^2}\,\Bigr)}
               {\Bigl(m\sqrt{\Delta x^2}\,\Bigr)^\frac{D-2}{2}}
\,,\quad \Bigl(m=\sqrt{V^2}\,\Bigr)
\,,\quad
\label{Propagator: massive}
\end{equation}
and thermal part,
\begin{equation}
\!i\Delta_{\sqrt{V^2}}^{\rm th}(x;x')=\!\int\!\! \frac{d^3p}{(2\pi)^3}
\frac{e^{i\mathbf{p}\cdot(\mathbf x-\mathbf x')}}{\omega_p}
              \frac{\cos\bigl[\omega_p(t\!-\!t')\bigr]}{e^{\beta \omega_p}\!-\!1}
\,, \quad\!\!\!
\biggl(\omega_p \!=\! \sqrt{\|\mathbf p\|^2 + m^2},\;\,m^2 = V^2,\; \beta=\frac{1}{k_B T}\biggr)
\,,
\label{finitetemp}
\end{equation}
where
\begin{equation}
\Delta x^ 2 = -\bigl(|\eta\!-\!\eta'|-i\epsilon\bigr)^2 +\|\mathbf x \!-\! \mathbf x'\|^2
\,,
\end{equation}
$K_\nu(z)$ denotes modified Bessel function of the second kind,
$k_B$ is the Boltzmann constant and $T$ is the temperature.
Note that the thermal part of the propagator is given in $D=4$, since it does not contribute to the one-loop divergences.

Equations~(\ref{prop_decomposition}) and~\eqref{Propagator} make the gauge dependence explicit: the transverse sector is independent of $\xi$ and, as expected, all gauge-parameter dependence resides in the longitudinal sector.
Using Eq.~\eqref{Propagator: massive}, we can further eliminate the inverse differential operator in Eq.~\eqref{Propagator}. To this end, we differentiate the scalar Green-function equation with respect to $V^2$, obtaining
\begin{equation}\label{UsefulID}
\frac{1}{\partial^2\!-\!V^2}
i\Delta_{\sqrt{V^2}}(x;x')
=
\frac{\partial}{\partial V^2}
i\Delta_{\sqrt{V^2}}(x;x')~.
\end{equation}
Consequently, the propagator~(\ref{Propagator}) can equivalently be expressed as,
\begin{align}
\!\!i[_\nu\Delta_\alpha](x;x')&=
\eta_{\nu\alpha}\,
i\Delta_{\sqrt{V^2}}(x;x')
- (1-\xi)
\left(\partial_\nu\!-\!V_\nu\right)
\left(\partial_\alpha\!+\!V_\alpha\right)
\frac{\partial}{\partial V^2}
i\Delta_{\sqrt{V^2}}(x;x')
\,,\!
\label{final_propagator: vacuum part}
\end{align}
with
\begin{equation}
  i\Delta_{\sqrt{V^2}}(x;x')=i\Delta^{\rm v}_{\sqrt{V^2}}(x;x')+i\Delta_{\sqrt{V^2}}^{\rm th}(x;x')
\,.
\label{scalar propagator: sum of vacuum and thermal}  
\end{equation}

\subsection{The parity odd propagator}
\label{The parity odd propagator}

In the case when $V_\alpha=0$ the kinetic operator~(\ref{Kinetic matrix}) simplifies to,
\begin{equation}
 D_\xi'^{\mu\nu}\Bigr|_{V=0}
  =\eta^{\mu\nu}\partial^2
    -\left(1-\frac{1}{\xi}\right)\partial^\mu\partial^\nu
    -\epsilon^{\mu\nu\rho\alpha} W_\rho\partial_\alpha
\,,
\label{Kinetic matrix: parity odd}
\end{equation}
In this case one can introduce a set of four projectors,
\begin{eqnarray}
\!\!
P_{\pm} = \frac12\bigl(P_T\!-\!P_\perp \!\pm\! i P_W\bigr)
\,,\; P_\perp^{\mu\nu} = \frac{W_\perp^\mu W_\perp^\nu}{W_\perp^2}
\,,\;  P_L^{\mu\nu} = \frac{\partial_\mu \partial_\nu}{\partial^2}
\,,\; P_T^{\mu\nu} = \eta^{\mu\nu}\!-\!P_L^{\mu\nu}
\,,\;  P_W^{\mu\nu} = \frac{\epsilon^{\mu\nu\rho\sigma}W_\rho\partial_\sigma}
                       {\sqrt{\Delta_W}}
\,,\quad\;\,
\label{projectors parity odd}
\end{eqnarray}
where $\Delta_W=(W\cdot\partial)^2 \!-\! W^2\partial^2>0$ for $W^2>0$ spacelike,
which is what we assume in this work;
$W_\perp^2 =W_\perp\cdot W_\perp = \frac{1}{\partial^2}\left(W^2\partial^2\!-\!(W\cdot\partial)^2\right)$, and 
$W_\perp^\mu = W^\mu - \frac{W\cdot\,\partial}{\partial^2}\partial^\mu$, 
which is transverse $\partial\cdot W_\perp = W_\perp\cdot\partial =0$. 
One can check that the projectors in~(\ref{projectors parity odd})
satisfy $P_i\cdot P_j = P_i \delta_{ij}\,(i=+,-,\perp,L)$ and they decompose unity, 
\begin{equation}
P_{+}+P_{-}+P_{\perp}+ P_{L} = \mathbb{I}
\,.
\label{decomposition of unity}
\end{equation}
The kinetic operator~(\ref{Kinetic matrix: parity odd}) can be recast in terms of the projectors as, 
\begin{equation}
 D_\xi'^{\mu\nu}\Bigr|_{V=0}
  =P_+^{\mu\nu}\Bigl(\partial^2+i\sqrt{\Delta_W}\,\Bigr)
          +P_-^{\mu\nu}\Bigl(\partial^2-i\sqrt{\Delta_W}\,\Bigr)
          +\biggl[P_\perp^{\mu\nu}+\frac{1}{\xi}P_L^{\mu\nu}\biggr]\partial^2
\,.
\label{Kinetic matrix: parity odd: 2}
\end{equation}
For the propagator we make the following {\it Ansatz},~\footnote{The projectors $P_\pm$ in~(\ref{propagator Ansatz: parity odd}) contain also $P_W$ in~(\ref{projectors parity odd}), whose norm includes a square-root operator,
$1/\sqrt{\Delta_W} =1/\sqrt{(W\cdot\partial)^2\!-\!W^2\partial^2}$. This operator drops out, however, when the first two contributions to the propagator in~(\ref{propagator Ansatz: parity odd}) 
are added, 
\begin{equation}
[P_+]_{\nu\alpha}i\Delta_+ +[P_-]_{\nu\alpha}i\Delta_-
   =\left\{\bigl([P_T]_{\nu\alpha}-[P_\perp]_{\nu\alpha}\bigr)\partial^2 
    - \epsilon_{\nu\alpha\beta\gamma}W^\beta\partial^\gamma\right\}F(x;x')
\,,
\label{propagator Ansatz: parity odd: first two}
\end{equation}
where the last term is responsible for parity violation.}
\begin{equation}
i[{}_\nu\Delta_\alpha]
  =[P_+]_{\nu\alpha}i\Delta_+ +[P_-]_{\nu\alpha}i\Delta_-
    + [P_\perp]_{\nu\alpha}i\Delta_\perp  + [P_L]_{\nu\alpha}i\Delta_L
\,.
\label{propagator Ansatz: parity odd}
\end{equation}
Inserting this into~(\ref{eq:propagator})
and taking account of~(\ref{Kinetic matrix: parity odd: 2}) gives four equations,
\begin{equation}
\Bigl(\partial^2\pm i\sqrt{\Delta_W}\,\Bigr)i\Delta_\pm(x;x') = i\hbar \delta^D(x\!-\!x')
\,,\quad
   \partial^2 i\Delta_\perp (x;x') 
   =  \frac{1}{\xi}\partial^2 i\Delta_L (x;x') 
    = i\hbar \delta^D(x\!-\!x') 
\,.\qquad
\label{propagator Ansatz: parity odd 2}
\end{equation}
The latter two equations are solved by massless scalar propagators,
\begin{equation}
i\Delta_\perp (x;x') =  \frac{1}{\xi} i\Delta_L (x;x') = i\Delta_0 (x;x')
\,,\quad
\label{massless propagators}  
\end{equation}
where 
\begin{equation}
 i\Delta_0 (x;x') = i\Delta_0^{\rm v} (x;x') + i\Delta_0^{\rm th} (x;x')
 \,,
\label{massless propagators}  
\end{equation}
with (see (\ref{finitetemp})),
\begin{equation}
 i\Delta_0^{\rm v} (x;x') = \frac{\Gamma\left(\frac{D-2}{2}\right)}{4\pi^\frac{D}{2}}\left(\frac{1}{\Delta x^2}\right)^\frac{D-2}{2}
 \,,\quad
 i\Delta_0^{\rm th} (x;x') = \int\!\frac{d^3p}{(2\pi)^3}
 \frac{e^{i\mathbf{p}\cdot(\mathbf x-\mathbf x')}}{\|\mathbf{p}\|}
 \frac{\cos\bigl[\|\mathbf{p}\|(\eta\!-\!\eta')\bigr]}{e^{\beta \|\mathbf{p}\|}\!-\!1}
 \,.
\label{massless propagators 2}  
\end{equation}
The projector $P_L$ in~(\ref{propagator Ansatz: parity odd}) contains $1/\partial^2$, which is the usual massless pole, while $P_T$ contains 
$1/[\partial^2 - (W\cdot \partial)^2/W^2]$, which in momentum space corresponds to the pole,
\begin{equation}
(q^0)_\perp^2 - i\epsilon = \Omega_\perp^2 = \|\mathbf{q}\|^2 -\frac{(W\cdot q)^2}{W^2}
\,.\qquad
\label{Pperp pole}    
\end{equation}
For a spacelike vector of the form, $W^\alpha = (0,\mathbf{W})$, $\Omega_\perp^2$ is positive, 
\begin{equation}
(q^0)_\perp^2 - i\epsilon = \Omega_\perp^2 
       = \|\mathbf{q}\|^2 -\frac{(\mathbf{W}\cdot \mathbf{q})^2}{\|\mathbf{W}\|^2} \geq 0
\,,\qquad
\label{Pperp pole 2}    
\end{equation}
ensuring stability of the problem. 
For the other two propagator components in~(\ref{propagator Ansatz: parity odd 2}) we can make the {\it Ansatz},
\begin{equation}
i\Delta_\pm(x;x') = \Bigl(\partial^2\mp i\sqrt{\Delta_W}\,\Bigr)F(x;x')
\,,
\label{propagator Ansatz: parity odd 3}
\end{equation}
such that the scalar structure function $F(x;x')$ obeys, 
\begin{equation}
\Bigl(\partial^4 + \Delta_W \Bigr)F(x;x') 
= \Bigl(\partial^4 + (W\cdot\partial)^2 
 \!-\!W^2\partial^2\Bigr)F(x;x') =  i\hbar \delta^D(x\!-\!x')
\,.
\label{propagator Ansatz: parity odd 4}
\end{equation}
This can be easily solved in Fourier space, 
\begin{equation}
 F(x;x') = \int \!\frac{{\rm d}^Dq}{(2\pi)^D}{\rm e}^{i q\cdot(x-x')}F(q^\mu) 
\,,
\label{Fourier transform of F(x;x')}
\end{equation}
such that for the vacuum contribution $F_{\rm v}(q^\mu)$ we have,
\begin{equation}
F_{\rm v}(q^\mu) =\frac{i\hbar}{(q^2-i\epsilon) \bigl(q^2+W^2 -i\epsilon\bigr) 
  - \bigl[W^\alpha(q_\alpha - i\delta_\alpha^0 {\rm sign} (q^0)\tilde\epsilon)\bigr]^2}
\,,
\label{propagator Ansatz: parity odd 5}
\end{equation}
with $2\tilde\epsilon |q^0| = \epsilon$. The pole structure 
in~(\ref{propagator Ansatz: parity odd 5}) agrees 
with~\cite{Andrianov:1998ay,Adam:2001ma,BaetaScarpelli:2003yd}. 
For simplicity we consider here a spacelike $W^\alpha = (0,\mathbf W)$, for which
the poles simplify to, 
\begin{equation}
 (q^0)_\pm^2 + i\epsilon = \Omega_\pm^2 = \|\mathbf{q}\|^2 
  + \frac12\|\mathbf{W}\|^2
 \pm \sqrt{\frac14\|\mathbf{W}\|^4+(\mathbf{W}\cdot\mathbf{q})^2} \geq 0
 \,,\qquad
\label{the poles Omega+-} 
\end{equation}
where $\Omega_-$ and $\Omega_+$ correspond to massless and massive poles, respectively.
One can insert~(\ref{propagator Ansatz: parity odd 5}) into~(\ref{Fourier transform of F(x;x')}) 
and use contour integration to integrate over $q^0$ to obtain,
\begin{equation}
 F_{\rm v}(x;x') = \int \frac{{\rm d}^{D-1}q}{(2\pi)^{D-1}}
  {\rm e}^{i \mathbf{q}\cdot(\mathbf{x}-\mathbf{x}')}
   \left[\Theta(\Delta \eta)F_{\rm v}^{(+)}(\Delta \eta,\mathbf{q})
             +\Theta(-\Delta \eta)F_{\rm v}^{(-)}(\Delta \eta,\mathbf{q})\right]
\,,
\label{Fourier transform of F(x;x') 2}
\end{equation}
where $F_{\rm v}^{(\pm)}$ denote the positive and negative frequency vacuum Wightman functions,
\begin{equation}
 F^{(\pm)}_{\rm v}(\Delta\eta;\mathbf{q}) 
  = \frac{\hbar}{\sqrt{\|\mathbf{W}\|^4
           +4(\mathbf{W}\cdot\mathbf{q})^2}}
  \left[ 
  \frac{{\rm e}^{\mp i \Omega_+\Delta\eta}}{2\Omega_+}
   - \frac{{\rm e}^{\mp i \Omega_-\Delta\eta}}{2\Omega_-}
  \right] 
\,,
\label{vacuum Wightman functions F}
\end{equation}
such that, as expected, $ F^{(-)}_{\rm v} = \bigl\{ F^{(+)}_{\rm v}\bigr\}^*$.
The thermal part of the propagator form factor $F_{\rm th}$ can be obtained from 
$F^{(+)}_{\rm v}+ F^{(-)}_{\rm v}$,
\begin{equation}
 F_{\rm th}(x;x')   = \int\frac{{\rm d}^3 q}{(2\pi)^3}\frac{\hbar {\rm e}^{i\mathbf{q}\cdot(\mathbf{x}-\mathbf{x}')}}
       {\sqrt{\|\mathbf{W}\|^4
           +4(\mathbf{W}\cdot\mathbf{q})^2}}
  \left[ 
  \frac{\cos[\Omega_+\Delta\eta]}{\Omega_+}\frac{1}{{\rm e}^{\beta\Omega_+}-1} 
   - \frac{\cos[\Omega_-\Delta\eta]}{\Omega_-}  \frac{1}{{\rm e}^{\beta\Omega_-}-1} 
  \right]
\,.
\label{thermal Wightman functions F}
\end{equation}
One can explicitly perform the angular integrals in~(\ref{Fourier transform of F(x;x') 2})
and~(\ref{thermal Wightman functions F}), but the final integral over $\|\mathbf{q}\|$ must be performed numerically. This completes our discussion of the parity violating propagator.

\subsection{The general propagator}
\label{The general propagator}

To derive the propagator for the kinetic operator~(\ref{Kinetic matrix}) with $V, W \neq0$, 
we begin by constructing the projector basis, which is a generalization of the parity odd basis~(\ref{projectors parity odd}) in which the derivatives get shifted by $\pm V^\mu$. 
We introduce a shorthand notation, 
\begin{align}
&{D^{\pm}}{}^\mu = \partial^\mu \pm V^\mu,
&D^-\!\cdot D^+ = D^+\!\cdot D^- = \partial^2\!-\!V^2
\,,\quad
\label{ShiftedDerivatives}
\end{align}
in terms of which we can define the longitudinal and transverse projectors, 
\begin{align}
P_L^{\mu\nu} &= \frac{{D^-}^\mu {D^+}^\nu}{D^-\!\cdot D^+}
\,, 
&P_T^{\mu\nu} = \eta^{\mu\nu}
 -\frac{{D^-}^\mu {D^+}^\nu}{D^-\!\cdot D^+}
 \,.
\label{DefDpm}
\end{align}
Next, the perpendicular projector is defined as, 
\begin{align}
    P_\perp^{\mu\nu} &=
 \frac{W_\perp^{-\mu}W_\perp^{+\nu}}{W_\perp^-\cdot W_\perp^+}
 \,,\qquad
W_\perp^{-\mu} = W^\mu - \frac{W\cdot D^+}{D^-\cdot D^+}{D^-}^\mu
\,,\quad 
W_\perp^{+\mu}= W^\mu - \frac{W\cdot D^-}{D^-\cdot D^+}{D^+}^\mu
\,.\qquad 
\label{perpendicular projector: gen}
\end{align}
We also define the anti-symmetric tensor,
\begin{align}
{P^{(\pm)}_W}{}^{\mu\nu} &=
 \frac{\epsilon^{\mu\nu\rho\sigma}W_\rho D^{\pm}_{\sigma}}
 {\sqrt{(W\cdot D^+)(W\cdot D^-)-W^2D^+\cdot D^-}}
\,,
\end{align}
such that squaring it gives, 
\begin{align}
    P_{W}^{(-)}\cdot P_W^{(+)}= -\bigl(P_T\!-\!P_\perp\bigr)~,
\end{align}
which will allow us to complete the set of projectors. 
The parity odd operator $P_W^{(\pm)}$ acts as,
\begin{align}
   & P_L\!\cdot P_W^{(+)}=P_W^{(-)}\cdot P_L=0~,~~P_T\!\cdot P_W^{(+)}= P_W^{(+)}\,,~~
   P_W^{(-)}\cdot P_T=P_W^{(-)},~~
    P_\perp\!\cdot P_W^{(+)}=P_W^{(-)}\cdot P_\perp=0~.
\end{align}
These then motivate the definition of the final two projectors,
\begin{align}
    P_{\pm}^{(\pm)}=\frac12 \left(P_T-P_\perp \pm i P_W^{(\pm)}\right)
\,,
\label{Ppm projectors: general}
\end{align}
which complete the set of projectors. These projectors are idempotent,
\begin{equation}
P_\pm^{(\mp)}\cdot P_\pm^{(\pm)} =P_\pm^{(\mp)} 
\,,\;\;
P_\perp \cdot P_\perp = P_\perp
\,,\;\;
P_L \cdot P_L = P_L
\,,\;\;
\label{idempotency relation}
\end{equation}
orthogonal,
\begin{equation}
P_\pm^{(\mp)}\!\cdot P_\mp^{(\pm)} = 0
\,,\;\;
 P_\pm^{(-)}\!\cdot P_\perp =  P_\perp\!\cdot P_\pm^{(+)} =0
\,,\;\;
  P_\pm^{(-)}\!\cdot P_L =  P_L\!\cdot P_\pm^{(+)} =0
\,,\;\;
 P_L\cdot P_\perp =  P_\perp\cdot P_L = 0
\,,\quad
\label{orthogonality relation}
\end{equation}
and complete,
\begin{equation}
P_+^{(\mp)} + P_-^{(\mp)} + P_\perp + P_L = \mathbb{I} 
\,.
\label{completeness relation}
\end{equation}
Note that the ordering of the covariant derivatives $D^{+\mu}$ and $D^{-\mu}$ in the projectors matters. In the projectors above, $D^{-\mu}=\partial^\mu-V^\mu$ appears first and $D^{+\mu}=\partial^\mu+V^\mu$ second. The opposite ordering is obtained by transposing the relations in Eqs.~(\ref{idempotency relation})--(\ref{completeness relation}), which is equivalent to flipping the sign of $V^\mu$, and all of these relations hold for this ordering as well. In this sense, the problem is symmetric under $V^\mu\to -V^\mu$.

With these remarks in mind we can decompose the kinetic operator~(\ref{Kinetic matrix}) as, 
\begin{align}
    D'^{\mu\nu}_\xi =& {P_+^{(-)}}{}^{\mu\nu}\left(D^-\!\cdot D^+\! 
    +i \sqrt{\Delta_{WV}}\right)
    +{P_-^{(-)}}{}^{\mu\nu}\left(D^-\!\cdot D^+\! 
    -i \sqrt{\Delta_{WV}}\right)+ \left(P_\perp^{\mu\nu}+\frac1\xi P_L^{\mu\nu}\right)D^-\!\cdot D^+
\,,
\end{align}
where $\Delta_{WV}= (W\cdot D^+)(W\cdot D^-)-W^2D^+\cdot D^-$. 
By decomposing the propagator as,
\begin{align}
   i\left[{}_\nu\Delta_\alpha\right]= P^{(+)}_+ i\Delta_+ + P_-^{(+)}i\Delta_-+ P_\perp i\Delta_\perp+ P_L i\Delta_L
   \,,
\end{align}
inserting it in~(\ref{eq:propagator}) and using 
the completeness relation~(\ref{completeness relation}), we obtain a set of four equations,
\begin{align}
\Bigl[\bigl(\partial^2-V^2\bigr)\pm i \sqrt{\Delta_{WV}}\,\Bigr]i\Delta_{\pm}(x;x')
=i\hbar \delta^{D}(x\!-\!x')\,,~~~~ 
\bigl(\partial^2\!-\!V^2\bigr)i \Delta_\perp
= \frac1\xi \bigl(\partial^2\!-\!V^2\bigr) i \Delta_L= i\hbar \delta^{D}(x\!-\!x') 
\,.
\end{align}
The perpendicular and longitudinal equations can be solved in terms of the massive propagator from subsection~\ref{The parity even propagator},
\begin{align}
    i\Delta_\perp (x;x') =  \frac{1}{\xi} i\Delta_L (x;x') = i\Delta_{\sqrt{V^2}}(x;x')~.
\end{align}
The two parity breaking propagators can be solved in terms of one scalar 
structure function $G$ ({\it cf.} 
Eqs.~(\ref{propagator Ansatz: parity odd 3})--(\ref{propagator Ansatz: parity odd 4})),
\begin{align}
    i\Delta_{\pm}(x;x')=\Bigl[\bigl(\partial^2\!-\!V^2\bigr)
        \mp i \sqrt{\Delta_{WV}}\Bigr]G(x;x')~,
\label{structure function G}
\end{align}
so that the structure function $G(x;x')$ obeys
\begin{align}
    \left[\partial^4-2 X^2 \partial^2 
     +\left(W\cdot \partial\right)^2+m^4\right]G(x,x')
      =i \hbar \delta^{D}(x-x')~,
\end{align}
where $X$ and $m$ are constant parameters defined as 
\begin{align}
    m^4=V^4+W^2 V^2-(W\cdot V)^2~,
    ~~~ X= \sqrt{V^2+\frac12W^2} 
\nonumber~.
\end{align}
After Fourier transforming and completing the square, we obtain
\begin{align}\label{GeneralProp}
{G}_{\rm v}(q^\mu)=\frac{i\hbar}{[q^2+V^2+\frac12W^2
       -i\epsilon]^2
               -\Bigl[\frac{1}{4}W^4+(V\cdot W)^2\Bigr]-\left[W^\alpha(q_\alpha -i\delta^0_\alpha{\rm sign}(q^0)\tilde\epsilon \right]^2}
\,.
\end{align}
Supposing there exists a common frame where both $V$ and $W$ are purely space-like, we can see that the poles read,
\begin{align}
(q^0)_\pm^2+i\epsilon=\Omega_{G\pm}^2
=\|\mathbf q\|^2+\|\mathbf V\|^2
+\frac12\|\mathbf W\|^2
\pm\sqrt{
\frac14\|\mathbf W\|^4+
(\mathbf W\cdot\mathbf V)^2+
(\mathbf W\cdot\mathbf q)^2
} \geq 0
\,,
\label{dispersion relation: general}
\end{align}
where, unlike in the parity odd case, both $\Omega_{G-}$ and $\Omega_{G+}$ correspond to massive poles. The inequality in~(\ref{dispersion relation: general}) follows from 
$(\mathbf W\cdot\mathbf V)^2 \leq\|\mathbf W\|^2\|\mathbf V\|^2$  and
$(\mathbf W\cdot\mathbf q)^2 \leq\|\mathbf W\|^2\|\mathbf q\|^2$. Inserting \eqref{GeneralProp} into the Fourier transform of $G(x;x')$ and using contour integration over $q^0$ we obtain 
\begin{align}
G_{\rm v}(x;x')={}&
\int\frac{{\rm d}^{D-1}q}{(2\pi)^{D-1}}
{\rm e}^{i\mathbf q\cdot(\mathbf x-\mathbf x')}\left[
\Theta(\Delta\eta)G_{\rm v}^{(+)}(\Delta\eta,\mathbf q)
+\Theta(-\Delta\eta)G_{\rm v}^{(-)}(\Delta\eta,\mathbf q)\right]
\,,
\label{general form factor G: vacuum}
\end{align}
where $G_{\rm v}^{(\pm)}$ represents the positive and negative frequency Wightman functions
\begin{align}
G_{\rm v}^{(\pm)}(\Delta\eta;\mathbf q)
={}&\frac{\hbar}{
\sqrt{\|\mathbf W\|^4+
4(\mathbf W\cdot\mathbf V)^2+
4(\mathbf W\cdot\mathbf q)^2}}\left[
\frac{{\rm e}^{\mp i\Omega_{G+}\Delta\eta}}{2\Omega_{G+}}
-\frac{{\rm e}^{\mp i\Omega_{G-}\Delta\eta}}{2\Omega_{G-}}
\right]
\,,
\end{align}
while the thermal part of the general propagator form factor $G_{\rm th}$ is,
\begin{align}
G_{\rm th}(x;x')={}&
\int\frac{{\rm d}^3q}{(2\pi)^3}\frac{\hbar{\rm e}^{i\mathbf q\cdot(\mathbf x-\mathbf x')}}
{\sqrt{\|\mathbf W\|^4+
4(\mathbf W\cdot\mathbf V)^2+
4(\mathbf W\cdot\mathbf q)^2}}
\nonumber\\
&\times\left[
\frac{\cos[\Omega_{G+}\Delta\eta]}{\Omega_{G+}}
\frac{1}{{\rm e}^{\beta\Omega_{G+}}-1}
-\frac{\cos[\Omega_{G-}\Delta\eta]}{\Omega_{G-}}
\frac{1}{{\rm e}^{\beta\Omega_{G-}}-1}
\right]
\,,
\label{general form factor G: thermal}
\end{align}
The total form factor is the sum of the two contributions given in Eqs~(\ref{general form factor G: vacuum}) and~(\ref{general form factor G: thermal}), $G=G_{\rm v}+G_{\rm th}$. 

In summary, in this section we have constructed the GEM propagator in cosmological spacetimes and shown that GEM photons exhibit massive propagation and parity-violating birefringence. These are the central results of this work. In the remainder of the paper, we show how they can be applied to loop calculations, taking the energy-momentum tensor as one of the simplest examples. For computational simplicity, we restrict our analysis to the parity-even case; the parity-odd and general cases can be treated analogously, albeit with more effort.

\subsection{Ghost propagator}
\label{Ghost propagator}

To obtain correct perturbative results in averaged gauge-fixing procedures such as the one used here, one must include the Faddeev-Popov ghost propagator and vertices in the perturbative computations. Starting with the gauge-fixing action~(\ref{gauge fixing action}), a standard derivation yields the covariant ghost action,
\begin{align}
S_{\mathrm{gh}}
\simeq\int d^Dx\,\sqrt{-g}\,\mathcal{L}_{\mathcal{F}}
\left[-g^{\mu\nu}(\partial_\mu\bar c)(\partial_\nu c)\right]
\,,
\label{ghost action: cov}
\end{align}
where $c$ and $\bar c$ denote the ghost and anti-ghost Grassmann (anti-commuting) fields. 
As for the gauge field, it is convenient to rescale the ghost fields as
$c = \mathcal{L}^{-1/2}_{\mathcal F}\,\tilde{c}$ and $\bar c = \mathcal{L}^{-1/2}_{\mathcal F}\,\tilde{\bar c}$, after which the action~(\ref{ghost action: cov}) becomes,
\begin{align}
S_{\mathrm{gh}}
\simeq\int d^Dx\sqrt{-g}
\left[-g^{\mu\nu}(\partial_\mu\tilde{\bar c})(\partial_\nu \tilde{c})
-\mathcal{V}^2\tilde{\bar c} \tilde{c}\right]
\,,
\label{ghost action}
\end{align}
where $\mathcal{V}^2=g^{\mu\nu}V_\mu V_\nu$.
After a Weyl rescaling, 
\begin{equation}
 {
\tilde{c}
=
a^{-\frac{D-2}{2}}c',
\qquad
\tilde{\bar c}
=
a^{-\frac{D-2}{2}}\bar c'.
}
\label{Weyl rescaling of ghosts}
\end{equation}
the action~(\ref{ghost action}) becomes,
\begin{align}
S_{\mathrm{gh}}
 &=
\int d^Dx
\left\{
- \eta^{\mu\nu}
(\partial_\mu\bar c')
(\partial_\nu c')
-
\left[V^2-\frac{D\!-\!2}{2}\mathcal{H}'-\frac{(D\!-\!2)^2}{4}\mathcal{H}^2\right]\bar c'c'
\right\}
\nonumber\\
& \stackrel{\rm ad.\,limit}{\longrightarrow} 
\int d^Dx
\left\{
- \eta^{\mu\nu}
(\partial_\mu\bar c')
(\partial_\nu c')
- V^2\bar c'c'
\right\}
\,,
\label{ghost action: leading adiabatic order}
\end{align}
where we integrated the terms with a single derivative by parts and dropped the resulting boundary terms. The second line of Eq.~(\ref{ghost action: leading adiabatic order}) gives the leading adiabatic action in powers of $\mathcal{H}$. Note also that, in contrast with the gauge field, the ghost action breaks Weyl invariance even in $D=4$. Consequently, no strong Weyl-symmetry breaking in gauge-sector loops should be expected only in fully fixed gauges, such as the Coulomb gauge, where ghosts are redundant.

The action~(\ref{ghost action: leading adiabatic order}) implies the ghost propagator equation of motion, 
\begin{equation}
 \bigl(\partial^2-V^2\bigr)i\Delta_{\rm gh}(x;x') = i\hbar \delta^D(x\!-\!x')
\,,\quad
\label{ghost propagator equation}
\end{equation}
where the ghost propagator is defined as, 
\begin{equation}
i\Delta_{\mathrm{gh}}(x;x') = \bigl\langle T\bigl[\hat c'(x)\hat{\bar c}'(x')
 \bigr]\bigr\rangle
\,.
\label{ghost propagator: definition}
\end{equation}
It is solved by the scalar part of the gauge-field propagator
given in Eqs.~(\ref{Propagator: massive})--(\ref{finitetemp}),
\begin{equation}
 {
i\Delta_{\mathrm{gh}}(x;x')
=
i\Delta_{\sqrt{V^2}}(x;x')
}
\,.\qquad
\label{ghost propagator: solution}
\end{equation}

\section{One-loop energy-momentum tensor}
\label{One-loop energy-momentum tensor}

The energy-momentum tensor associated with the gauge-field fluctuations is
obtained directly by varying the total quadratic action~(\ref{action GEM}) 
and~(\ref{gauge fixing action}) with respect to the metric,
\begin{equation}
T_{\mu\nu}^{(2)}
=
-\frac{2}{\sqrt{-g}}\,
\frac{\delta\bigl(S_{\rm GEM}^{(2)}\!+\!S_{\xi}\bigr)}{\delta g^{\mu\nu}}
\,.
\label{eq:Tmunu_definition}
\end{equation}
%
Performing the variation for the quadratic action retained at the leading adiabatic order, one obtains,
\begin{align}
T_{\mu\nu}^{(2)}
&=a^{2-D}\Bigg\{
  \!-\!\frac{1}{4}\eta_{\mu\nu}\mathcal{L}_\mathcal{F}\,\tilde f_{\alpha\beta}
\tilde f_{\rho\sigma}\eta^{\alpha\rho}\eta^{\beta\sigma}
\!+\mathcal{L}_\mathcal{F}\,\eta^{\alpha\beta}\tilde f_{\alpha\mu}\tilde f_{\beta\nu}
-\frac{1}{2\xi}\eta_{\mu\nu} \mathcal{L}_\mathcal{F}\,
\eta^{\alpha\gamma}\eta^{\beta\delta}
(\partial_\gamma\tilde a_\beta)
(\partial_\delta\tilde a_\alpha)
\nonumber\\
&\hskip 1.5cm
 +\frac{2\mathcal{L}_\mathcal{F}}{\xi}\,\eta^{\alpha\beta}(\partial_\beta\widetilde a_\mu)(\partial_\nu\widetilde a_\alpha)\Bigg\}
\,,
\label{eq:Tmunu_tilde}
\end{align}
where we assumed $\partial_\alpha\mathcal{L}_\mathcal{G}=0$.
Expressing the field in terms of the canonical variable
$a'_\mu = \mathcal{L}_{\mathcal{F}}^{1/2}\tilde a_\mu$
defined in~(\ref{introducing a'}), and canonically quantizing the corresponding 
field operator $\hat a'_\mu$, we can rewrite the one-loop energy-momentum tensor in~(\ref{eq:Tmunu_tilde}) in terms of the propagator~(\ref{final_propagator: vacuum part}), yielding~\footnote{In calculating the energy–momentum tensor, we use $T^*$ ordering. Its difference from the standard 
$T$ ordering consists of terms generated when the ordering operation is commuted through the vertex derivatives. The resulting ultralocal terms vanish in dimensional regularization, so the two prescriptions yield physically equivalent results.}
\begin{align}
\,\left\langle
T^*\!\left[\hat{T}_{\mu\nu}(x)\right]
\right\rangle_{\!1\text{-loop}}
\!={}
a^{2-D}
\Bigg\{
-&\eta_{\mu\nu} \eta^{\alpha\rho}\eta^{\beta\sigma}
\bigl(\partial'_{\rho]}\!-\!V'_{\rho]}\bigr)\bigl(\partial_{[\alpha}\!-\!V_{[\alpha}\bigr)
i\bigl[{}_{\beta]}\Delta_{[\sigma}\bigr](x;x') 
\label{eq:Tmunu: 1 loop}
\\
&\hskip -0.2cm
+4 \eta^{\alpha\beta}
\bigl(\partial'_{\beta]}\!-\!V'_{\beta]}\bigr)\bigl(\partial_{[\alpha}\!-\!V_{[\alpha}\bigr)
i\bigl[{}_{\mu]}\Delta_{[\nu}\bigr](x;x')
\nonumber\\
&\hskip -3.3cm
-\frac{1}{2\xi}
\eta_{\mu\nu}\eta^{\alpha\gamma}\eta^{\beta\delta}
\bigl(\partial'_{\delta}\!-\!V'_{\delta}\bigr)\bigl(\partial_{\gamma}\!-\!V_{\gamma}\bigr)
i\bigl[{}_{\beta}\Delta_{\alpha}\bigr](x;x')+\frac{2}{\xi}\,
\eta^{\alpha\beta}
\bigl(\partial'_{(\mu}\!-\!V'_{(\mu}\bigr)\bigl(\partial_{\beta}\!-\!V_{\beta}\bigr)
i\bigl[\,{}_{\nu)}\Delta_{\alpha}\bigr](x;x')
\Bigg\}_{{x'\rightarrow x}}
\,,
\nonumber
\end{align}
where the propagator, given in~(\ref{final_propagator: vacuum part}), is decomposed into vacuum and thermal contributions as in~(\ref{scalar propagator: sum of vacuum and thermal}). In what follows, we consider these contributions separately.

\subsection{Vacuum gauge contribution}
\label{Vacuum gauge contribution} 

The vacuum contribution is characterised by 
the massive scalar propagator~(\ref{Propagator: massive}), whose expansion is given in~\cite{BarrosoManchaEtAl-2020}, 
\begin{equation}
i\Delta^{\rm v}_{\sqrt{V^2}}(x;x')
=
\frac{(V^2)^{\frac{D-2}{2}}}{(4\pi)^{D/2}}
\left[\Gamma\!\left(1\!-\!\frac{D}{2}\right)
\sum_{n=0}^{\infty}
\frac{
\left(
\frac{V^2\Delta x^2}{4}
\right)^n
}{
\left(\frac{D}{2}\right)_n n!
}
+ \Gamma\!\left(\frac{D}{2}\!-\!1\right)
          \sum_{n=0}^{\infty}\frac{\Bigl(\frac{V^2\Delta x^2}{4}\Bigr)^{n-\frac{D-2}{2}}}
                                    {\Bigl(2-\frac{D}{2}\Bigr)_n n!}
\right]
\,.
\label{massive propagator: scalar series}
\end{equation}
To compute the energy–momentum tensor in~(\ref{eq:Tmunu: 1 loop}), we need the coincident and near-coincident limits of the propagator in~(\ref{massive propagator: scalar series}). At coincidence, only the integer-power series contributes, since all terms with 
$D$-dependent powers vanish in dimensional regularization.

From Eqs.~(\ref{eq:Tmunu: 1 loop}) and~(\ref{final_propagator: vacuum part}) we see that we need for the computation, 
\begin{equation}
\left[
i\Delta^{\rm v}_{\sqrt{V^2}}(x;x)
\right]
= \mathcal C_D \equiv
\frac{(V^2)^\frac{D-2}{2}}{(4\pi)^{D/2}}
\Gamma\!\left(1-\frac{D}{2}\right)
\,,\qquad
\left[
\frac{\partial}{\partial V^2}i\Delta^{\rm v}_{\sqrt{V^2}}(x;x)
\right]
= \frac{D\!-\!2}{2}\frac{1}{V^2} \,\mathcal C_D
\,,
\label{eq:coincidence_scalar}
\end{equation}
and
\begin{equation}
\left[
\partial_\mu\partial'_\nu
i\Delta^{\rm v}_{\sqrt{V^2}}(x;x')
\right]_{x'\rightarrow x}
=
-\,
\frac{V^2}{D}\mathcal C_D\,
\eta_{\mu\nu}
\,,\qquad
\left[
\partial_\mu\partial'_\nu \frac{\partial}{\partial V^2}
i\Delta^{\rm v}_{\sqrt{V^2}}(x;x')
\right]_{x'\rightarrow x}
=
-\frac{1}{2}\,\mathcal C_D \,
\eta_{\mu\nu}
\,,\qquad
\label{eq:coincidence_derivatives}
\end{equation}
while all terms involving a single derivative vanish at coincidence,
$\left[\partial_\mu i\Delta_{\sqrt{V^2}}(x;x') \right]_{x'\rightarrow x}=0$.
When these are inserted into~(\ref{eq:Tmunu: 1 loop}) one obtains the primitive vacuum contribution to the energy-momentum tensor,
\begin{align}
\left\langle T^*\left[\hat{T}_{\mu\nu}\right]
\right\rangle^{\text{1-loop}}_{\text{vac}}
\!= -\,a^{2-D}\,\frac{(V^2)^\frac{D-2}{2}}{(4\pi)^{D/2}}
\Gamma\!\left(1\!-\!\frac{D}{2}\right)\,\left(V^2\eta_{\mu\nu}
\!-\!D V_\mu V_\nu\right)
\,.
\label{Tmn: vacuum contribution: primitive}
\end{align}
Expanding this about $D=4$ gives,
\begin{align}
\left\langle
T\!\left[\hat{T}_{\mu\nu}\right]
\right\rangle_{\rm vac}^{1\text{-loop}}
={}&
-\frac{1}{a^2}
\frac{V^2}{16\pi^2}
\left(
V^2\eta_{\mu\nu}
-
D V_\mu V_\nu
\right)
\frac{2\mu^{D-4}}{D-4}
\left\{
1+
\frac{D-4}{2}
\left[
\ln\!\left(
\frac{V^2}{4\pi\mu^2a^2}
\right)
+\gamma_E-1
\right]
\right\}
\nonumber\\
&+\mathcal O\!\left((D\!-\!4)^2\right)
\,,
\label{Tmn: vacuum contribution: primitive expand}
\end{align}
where we introduced an arbitrary scale $\mu$ so that dimensionful quantities can be expanded in powers of $(D-4)$. One can check that the expression~(\ref{Tmn: vacuum contribution: primitive expand}) is independent of $\mu$, as it should be.
The pole at $D=4$ can be removed by a local
counterterm constructed from the scalar 
$\mathcal V^2 \equiv g^{\mu\nu}V_\mu V_\nu$,
\begin{equation}
S_{\rm ct}
=
\int d^D x\,\sqrt{-g}\,
Z_V
\left[
\frac{1}{2}
g^{\mu\nu}V_\mu V_\nu
\right]^2
\,,\qquad 
\left(V_\mu = \frac12\partial_\mu \ln\mathcal{L}_\mathcal{F}\right)
\,.
\label{counterterm_action}
\end{equation}
Its contribution to the energy-momentum tensor is,~\footnote{If, however, $V_\mu(x) = \frac12\partial_\mu\ln\mathcal{L}_{\mathcal F}(x)$ is taken to be a function of spacetime, the counterterm action~(\ref{counterterm_action}) becomes,
\begin{equation}
S_{\rm ct}
=
\int d^D x\,\sqrt{-g}\,
Z_V
\left[
\frac{1}{8}
g^{\mu\nu}\left(\partial_\mu \ln\mathcal{L}_\mathcal{F}\right)
\left(\partial_\nu \ln\mathcal{L}_\mathcal{F}\right)
\right]^2
\,.
\label{counterterm_action: more general}
\end{equation}
In this case, the metric dependence of $\mathcal{L}_{\mathcal F}$ must be taken into account in the variation, and the result~(\ref{Tmunu_counterterm}) changes accordingly. Here we assume that $V_\mu$ is a rigid one-form, in which case~(\ref{Tmunu_counterterm}) is correct.
}
\begin{equation}
T_{\mu\nu}^{\rm ct}
=
\frac{Z_V}{4a^2}
V^2
\left(
V^2\eta_{\mu\nu}
-
4V_\mu V_\nu
\right)
\,,
\label{Tmunu_counterterm}
\end{equation}
where we assumed that $V_\mu$ is a rigid 1-form, which is justified when it is constant. The counterterm action~(\ref{counterterm_action}), which contributes to the GEM effective action, is formally a higher-derivative term that is absent from the tree-level action~(\ref{action GEM}). This is not surprising, since gravity is non-renormalisable.

The following choice of the counterterm coupling constant in~(\ref{Tmunu_counterterm}),
\begin{equation}
Z_V
=
\frac{1}{4\pi^2}
\frac{2\mu^{D-4}}{D-4}
+
z_V^{\rm fin},
\label{eq:ZV}
\end{equation}
cancels the divergence in~(\ref{Tmn: vacuum contribution: primitive expand}). 
The renormalized one-loop contribution then becomes,
\begin{align}
\!\!\left\langle
T\!\left[\hat{T}_{\mu\nu}\right]
\right\rangle_{\rm vac,ren}^{1\text{-loop}}
={}&
-\frac{1}{a^2}
\frac{V^2}{16\pi^2}
\Bigg\{
\left(
V^2\eta_{\mu\nu}
-
4V_\mu V_\nu
\right)
\left[
\ln\!\left(
\frac{V^2}{4\pi\mu^2a^2}
\right)
+\gamma_E-1
-4\pi^2 z_V^{\rm fin}
\right]
-
2V_\mu V_\nu
\Bigg\}
\,.\!
\label{Tmunu_ren_conformal}
\end{align}
For minimal subtraction we set
\begin{equation}
z_V^{\rm fin}=0.
\end{equation}
It is instructive to rewrite the result~(\ref{Tmunu_ren_conformal})
entirely in terms of covariant quantities. We therefore define,
\begin{equation}
\mathcal V^2
\equiv
g^{\mu\nu}V_\mu V_\nu
=
\frac{V^2}{a^2}.
\label{eq:covariant_V2}
\end{equation}
In terms of this scalar, the minimally subtracted result takes the manifestly
covariant form
\begin{equation}
\left\langle
T\!\left[\hat T_{\mu\nu}\right]
\right\rangle_{\rm vac,ren}^{1\text{-loop}}
=
-\frac{\mathcal V^2}{16\pi^2}
\left\{
\left(
\mathcal V^2 g_{\mu\nu}
-
4V_\mu V_\nu
\right)
\left[
\ln\!\left(
\frac{\mathcal V^2}{4\pi\mu^2}
\right)
+\gamma_E-1
\right]
-
2V_\mu V_\nu
\right\}.
\label{Tmunu_ren_covariant}
\end{equation}
To exhibit the tensorial structure of the result, we introduce the unit
spacelike vector associated with $V_\mu$, assuming $\mathcal V^2> 0 $,
\begin{equation}
s_\mu
=
\frac{V_\mu}{\sqrt{\mathcal V^2}}
\,,\qquad 
\bigl(g^{\mu\nu} s_\mu s_\nu = 1 \bigr)
\,.\qquad
\end{equation}
Using these relations, Eq.~(\ref{Tmunu_ren_covariant}) becomes,
\begin{align}
\left\langle
T\left[\hat T_{\mu\nu}\right]
\right\rangle_{\rm vac,ren}^{1\text{-loop}}
=
 - \frac{\mathcal V^4}{16\pi^2}
\Bigg\{&
\left(
g_{\mu\nu}
-
4s_\mu s_\nu
\right)
\left[
\ln\!\left(
\frac{\mathcal V^2}{4\pi\mu^2}
\right)
+\gamma_E-1
\right]-
2s_\mu s_\nu
\Bigg\}.
\label{eq:Tmunu_ren_covariant}
\end{align}
For convenience, we introduce
\begin{equation}
\mathcal L_V(\eta)
\equiv
\ln\!\left(
\frac{\mathcal V^2}{4\pi\mu^2}
\right)
+\gamma_E-1
\,,
\label{LV_def}
\end{equation}
in terms of which Eq.~(\ref{eq:Tmunu_ren_covariant}) becomes,
\begin{equation}
\left\langle
T^*\!\left[\hat T_{\mu\nu}\right]
\right\rangle_{\rm vac,ren}^{1\text{-loop}}
=
-\frac{\mathcal V^4}{16\pi^2}
\left[
\mathcal L_V g_{\mu\nu}
-
\left(4\mathcal L_V+2\right)
s_\mu s_\nu
\right].
\label{Tmunu_fluid_form}
\end{equation}
Decomposing the energy-momentum tensor as a perfect fluid with a spacelike longitudinal fluid vector $s^\mu$,
for which $T_{\mu\nu} = -(\rho+\mathcal{P})\,s_\mu s_\nu + \mathcal{P}\,g_{\mu\nu}$, we obtain
$\mathcal{P}_{\rm v} = -\mathcal V^4\mathcal L_V/(16\pi^2)$,
$\rho_{\rm v}=-\mathcal V^4\bigl(3\mathcal L_V+2)/(16\pi^2)$, which give the equation of state,
\begin{equation}
w_{\rm v}\equiv\frac{p_{\rm v}}{\rho_{\rm v}}
  =\frac{\mathcal L_V}{3\mathcal L_V+2}
  =\frac{1}{3}\frac{1}{1+\frac{2}{3\mathcal L_V}}~,
\label{eos_parameter}
\end{equation}
which approaches the radiation equation of state, 
$w_{\rm v} \rightarrow 1/3$ in the limit $\mathcal L_V\rightarrow \pm \infty$.
Note that $\mathcal L_V$ in~(\ref{LV_def}) can be recast as,  
\begin{equation}
\mathcal L_V(\eta)
\equiv
\ln\!\left(
\frac{V^2}{4\pi\mu^2}
\right)
+\gamma_E-1  - 2\ln(a)
\,.
\label{LV: time dependence}
\end{equation}
The first term depends logarithmically on the renormalization scale $\mu$, an artifact of the perturbative approximation. The last term follows from the scaling of the covariant mass with the scale factor, $\mathcal V^2 \propto 1/a^2$. In an expanding universe, $\mathcal L_V$ decreases and eventually tends to $-\infty$. In this limit the equation of state approaches that of radiation,
\begin{equation}
   w_{\rm v} = \frac{\mathcal{P}_{\rm v}}{\rho_{\rm v} } \to \frac{1}{3}
\,\qquad 
\bigl(\mathcal{P}_{\rm v},\rho_{\rm v}>0\bigr) 
\,,\qquad
\label{vacuum equation of state: radiation}
\end{equation}
thus restoring Weyl (conformal) symmetry.

\subsection{Thermal gauge contribution}
\label{Thermal gauge contribution} 

For the thermal contribution to the propagator~(\ref{final_propagator: vacuum part}), 
we replace the scalar propagator by its finite-temperature part~\eqref{finitetemp}.
For the computation we need,
\begin{equation}
\!i\Delta_{\sqrt{V^2}}^{\rm th}(x;x)=\!\int\!\! \frac{d^3p}{(2\pi)^3}
\frac{1}{\omega_p} \frac{1}{e^{\beta \omega_p}\!-\!1}
              = - \frac{1}{2\pi^2\beta^2} \displaystyle\mathcal J_B(2,z)
\,,
\label{finitetemp: 1}
\end{equation}
where 
\begin{equation}
\displaystyle\mathcal J_B(n,z)
\equiv
\int_0^\infty dx\,
x^{\,n-2}
\ln\!\left(
1-e^{-\sqrt{x^2+z^2}}
\right)
\,,\qquad \left(z = \beta \sqrt{V^2}\right)
\,,
\label{bosonic thermal integral}
\end{equation}
is the bosonic thermal integral. Next we have, 
\begin{equation}
\left[\partial_\mu\partial'_\nu\!i\Delta_{\sqrt{V^2}}^{\rm th}(x;x')
      \right]_{x'\rightarrow x} 
      = - \frac{1}{2\pi^2\beta^4}
      \left[\delta_\mu^i\delta_\nu^j\delta_{ij} \displaystyle\mathcal J_B(4,z)         
   + \delta_\mu^0\delta_\nu^0
    \left(3\displaystyle\mathcal J_B(4,z) +z^2 \displaystyle\mathcal J_B(2,z) \right)
     \right]
\,,
\label{finitetemp: 2}
\end{equation}
such that the on-shell relation is satisfied,
\begin{equation}
\left[\bigl(\partial\cdot\partial'+V^2\bigr)i\Delta_{\sqrt{V^2}}^{\rm th}(x;x')
      \right]_{x'\rightarrow x} 
       = 0
\,.
\label{finitetemp: 3}
\end{equation}
We also need, 
\begin{equation}
\frac{\partial}{\partial V^2}  \displaystyle\mathcal J_B(n,z)  
       = -\beta^2\,(n\!-\!3) J_B(n\!-\!2,z)
\,, \quad (n>3)
\,.
\label{finitetemp: 4}
\end{equation}
With these intermediate results we can compute the spatial part of 
the energy-momentum tensor~(\ref{eq:Tmunu: 1 loop}),
\begin{equation}
\left\langle
T^*\Bigl[\hat{T}_{ij}\Bigr]
\right\rangle_{\mathrm{th}}^{\mathrm{1-loop}}
=
-\frac{2\delta_{ij}}{\pi^2}
\left(k_{\mathrm B}T\right)^4
\mathcal J_B(4,z)
-
\frac{2V_iV_j}{\pi^2}
\left(k_{\mathrm B}T\right)^2
\mathcal J_B(2,z)~,
\label{Tmn: thermal contribution: ij}
\end{equation}
and the temporal part,
\begin{equation}
\left\langle
T^*\Bigl[\hat{T}_{00}\Bigr]
\right\rangle_{\mathrm{th}}^{\mathrm{1-loop}}
=
-\frac{6}{\pi^2}
\left(k_{\mathrm B}T\right)^4
\mathcal J_B(4,z)
-
\frac{2\bigl(V^{\,2}+{V^0}^2\bigr)}{\pi^2}
\left(k_{\mathrm B}T\right)^2
\mathcal J_B(2,z)~,
\label{Tmn: thermal contribution: 00}
\end{equation}
and the space-temporal components vanish.

\subsection{Ghost contribution}
\label{Ghost contribution}

 The ghost contribution to the energy-momentum tensor can be obtained by varying the action~(\ref{ghost action}),
\begin{equation}
 {
T_{\mu\nu}^{\mathrm{gh}}
=
\partial_\mu\bar c\,\partial_\nu c
+
\partial_\nu\bar c\,\partial_\mu c
+
2V_\mu V_\nu\,\bar c c
-
g_{\mu\nu}
\left[\eta^{\alpha\beta} \partial_\alpha\bar c\,\partial_\beta c
          + V^2\bar c c
\right]
\,.\quad
}
\label{energy-momentum tensor: ghost}
\end{equation}
which, when expressed in terms of Weyl-rescaled fields becomes, to leading adiabatic order,
\begin{equation}
T_{\mu\nu}^{\mathrm{gh}}
= a^{2-D}\left[
\partial_\mu\bar c'\,\partial_\nu c'
+
\partial_\nu\bar c'\,\partial_\mu c'
+
2V_\mu V_\nu\,\bar c'c'
-
\eta_{\mu\nu}
\bigl(
\partial_\rho\bar c'\,\partial^\rho c'
+
V^2\bar c'c'\bigr)
\right]
\,.
\label{energy-momentum tensor: ghost 2}
\end{equation}
The corresponding one-loop contribution can be expressed in terms of 
the ghost propagator~(\ref{ghost propagator: definition})--(\ref{ghost propagator: solution}),
\begin{equation}
\!\left\langle
T^*\Bigl[\hat{T}_{\mu\nu}^{\mathrm{gh}}(x)\Bigr]
\right\rangle^{\mathrm{1-loop}}
= a^{2-D}\left\{\Bigl[ 
-\bigl(\partial_\mu\partial'_\nu 
+
\partial_\nu\partial_\mu' 
+
2V_\mu V_\nu \bigr)
+
\eta_{\mu\nu}
\bigl(
\partial\cdot\partial'
\!+\! V^2\bigr)\Bigr]i\Delta_{\rm gh}(x;x')
\right\}_{x'\rightarrow x}
\,.
\label{energy-momentum tensor: ghost 3}
\end{equation}

\medskip
\noindent
{\bf Vacuum ghost contribution.}
Taking account of Eq.~(\ref{ghost propagator: solution}) 
one can compute the vacuum ghost contribution to the one-loop energy-momentum tensor,
\begin{equation}
\left\langle
T^*\Bigl[\hat{T}_{\mu\nu}^{\mathrm{gh}}\Bigr]
\right\rangle_{\mathrm{vac}}^{\mathrm{1-loop}}
=
2a^{2-D} \left[
\frac{V^2}{D}\eta_{\mu\nu}
-
V_\mu V_\nu
\right]\mathcal C_D 
\,.
\end{equation}
When compared to the gauge-field contribution~(\ref{Tmn: vacuum contribution: primitive}) we see,
\begin{equation}
\left\langle
T^*\Bigl[\hat{T}_{\mu\nu}^{\mathrm{gh}}\Bigr]
\right\rangle_{\mathrm{vac}}^{\mathrm{1-loop}}
=
-\frac{2}{D}
\left\langle
T^*\Bigl[\hat{T}_{\mu\nu}\Bigr]
\right\rangle_{\mathrm{vac}}^{\mathrm{1-loop}}~,
\end{equation}
reducing the total bare vacuum contribution to,
\begin{equation}
\left\langle
T^*\Bigl[\hat{T}_{\mu\nu}\Bigr]
\right\rangle_{\mathrm{vac,tot}}^{\mathrm{1-loop}}
=
\frac{D-2}{D}
\left\langle
\hat{T}_{\mu\nu}
\right\rangle_{\mathrm{vac}}^{\mathrm{1-loop}}
\,.
\label{primitive energy momentum tensor: total}
\end{equation}
This relation tells us that, without the ghost, the vacuum fluctuations of the gauge field $a_\mu$ contribute $D$ degrees of freedom and the ghosts as $-2$ degrees of freedom. When added together one obtains $D-2$ degrees of freedom, which is the correct number of degrees of freedom of dynamical photons in $D$ dimensions~\cite{BarrosoManchaEtAl-2020}.
One can renormalise~(\ref{primitive energy momentum tensor: total})
by using the same counterterm energy momentum-tensor~(\ref{Tmunu_counterterm})  
resulting in the total renormalised gauge-plus-ghost vacuum contribution,
\begin{align}
\left\langle T\!\left[\hat T_{\mu\nu}\right]\right\rangle_{\rm vac,ren,tot}^{1\text{-loop}}
=&
-\frac{\mathcal V^2}{32\pi^2}\Bigg\{\left(\mathcal V^2g_{\mu\nu}
-4V_\mu V_\nu\right) \!\
\left[\ln\left(\frac{\mathcal V^2}{4\pi\mu^2}\right)+\gamma_E-\frac12\right]
-2V_\mu V_\nu\Bigg\}
\,.\quad 
\label{EMTVACUUMTOT}
\end{align}
When compared with~(\ref{Tmunu_ren_covariant}) we see that the coefficient 
in~(\ref{EMTVACUUMTOT}) is 1/2 of that in~(\ref{Tmunu_ren_covariant}), reflecting 
reduction in the degrees of freedom from four to two, as explained above. 
In addition, there is a minor change in
the definition of $\mathcal L_V$ in Eq.~(\ref{LV_def}), which has no consequence 
for the discussion of the equation of state in 
Eqs.~(\ref{eos_parameter})--(\ref{vacuum equation of state: radiation}).

\medskip
\noindent
{\bf Thermal ghost contribution.}
The ghost contributions to the thermal parts can be computed analogously  
to that of the gauge field in section~\ref{Thermal gauge contribution}.
For the spatial components one obtains,
\begin{equation}
\left\langle
T^*\Bigl[\hat{T}_{ij}^{\mathrm{gh}}\Bigr]
\right\rangle_{\mathrm{th}}^{\mathrm{1-loop}}
=
\frac{1}{a^2}\frac{\delta_{ij}}{\pi^2}\bigl(k_BT)^4 \mathcal{J}_B(4,z)
+
\frac{1}{a^2}\frac{V_iV_j}{\pi^2\beta^2}(k_BT)^2\mathcal{J}_B(2,z)~,
\end{equation}
and for the time components one gets,
\begin{equation}
\left\langle
T^*\Bigl[\hat{T}_{00}^{\mathrm{gh}}\Bigr]
\right\rangle_{\mathrm{th}}^{\mathrm{1-loop}}
=
\frac{1}{a^2}\frac{3}{\pi^2}\bigl(k_BT)^4 \mathcal{J}_B(4,z)
+
\frac{1}{a^2}\frac{V^2+V_0^2}{\pi^2}\bigl(k_BT)^2 \mathcal{J}_B(4,z)
\,.
\end{equation}
When compared to the corresponding gauge-field 
contributions~(\ref{Tmn: thermal contribution: ij})--(\ref{Tmn: thermal contribution: 00}) 
one obtains,
\begin{equation}
\left\langle
T^*\Bigl[\hat{T}_{\mu\nu}^{\mathrm{gh}}\Bigr]
\right\rangle_{\mathrm{th}}^{\mathrm{1-loop}}
=
-\frac12
\left\langle
T^*\Bigl[\hat{T}_{\mu\nu}\Bigr]
\right\rangle_{\mathrm{th}}^{\mathrm{1-loop}}
\,.\qquad
\end{equation}
The total thermal contribution is therefore:
\begin{equation}
\left\langle
T^*\Bigl[\hat{T}_{\mu\nu}\Bigr]
\right\rangle_{\mathrm{th,tot}}^{\mathrm{1-loop}}
=
\frac12
\left\langle
T^*\Bigl[\hat{T}_{\mu\nu}\Bigr]
\right\rangle_{\mathrm{th}}^{\mathrm{1-loop}}
\,.\qquad
\end{equation}
Explicitly for spatial and temporal parts,
\begin{equation}
\left\langle
T^*\Bigl[\hat{T}_{ij}\Bigr]
\right\rangle_{\mathrm{th,tot}}^{\mathrm{1-loop}}
=
-\frac{\delta_{ij}}{\pi^2}
(k_{\mathrm B}T)^4
\mathcal J_B(4,z)
-
\frac{V_iV_j}{\pi^2}
(k_{\mathrm B}T)^2
\mathcal J_B(2,z)
\,,\qquad
\label{Tmn GEM thermal: spatial}
\end{equation}
and
\begin{equation}
\left\langle T^*\Bigl[\hat{T}_{00}\Bigr]\right\rangle_{\mathrm{th,tot}}^{\mathrm{1-loop}}
=
-\frac{3}{\pi^2}(k_{\mathrm B}T)^4\mathcal J_B(4,z)
-\frac{V^2+V_0^2}{\pi^2}(k_{\mathrm B}T)^2\mathcal J_B(2,z)
\,.\qquad
\label{Tmn GEM thermal: termporal}
\end{equation}
Note that the trace of the thermal part of the energy-momentum tensor vanishes,
\begin{equation}
g^{\mu\nu}\left\langle
T^*\Bigl[\hat{T}_{\mu\nu}\Bigr]
\right\rangle_{\mathrm{th,tot}}^{\mathrm{1-loop}}
= 0
\,,\qquad
\label{thermal energy-momentum tensor: trace}
\end{equation}
This means that, even though the background vector field generates a photon mass, the thermal energy-momentum tensor remains Weyl-invariant, and the corresponding equation-of-state parameter is therefore that of radiation,
\begin{equation}
w_{\rm th} = \frac{\mathcal{P}_{\rm th}}{\rho_{\rm th}} = \frac13
\,,
\label{thermal equation of state parameter}
\end{equation}
which is an exact relation.

\section{Comparison with de Broglie-Proca theory}
\label{Comparison with de Broglie-Proca theory}

\medskip\noindent
{\bf Photon redshift.} In an expanding universe, dynamical GEM photons in the parity-even sector and in $D=4$ obey an Einstein-type on-shell dispersion relation. This relation is determined by the pole of the propagator~(\ref{Propagator: massive}), or, equivalently, by the zero of the kinetic operator~(\ref{eq:D_projected}). In momentum space, with 
$c=1$, it takes the form 
\begin{equation} 
p^2 + V^2 = 0 \;\Longrightarrow\; 
      (p^0)_\pm = \pm \omega_{\rm GEM}
\,, \quad \omega_{\rm GEM} 
 \equiv aE_{\rm GEM} = \sqrt{\|\mathbf{p}\|^2 + V^2}
 \,, 
 \quad (V^2>0)
 \,.\quad 
\label{GEM photon dispersion} 
\end{equation} 
By contrast, de Broglie–Proca photons obey the dispersion relation: 
\begin{equation} p^2 + a^2m^2 = 0 
\;\Longrightarrow\; 
(p^0)_\pm = \pm \omega_{\rm dBP}
\,, \quad 
\omega_{\rm dBP} \equiv aE_{\rm dBP} = \sqrt{\|\mathbf{p}\|^2 + (am)^2}
\,. 
\label{dB-Proca photon dispersion} 
\end{equation} 
In both cases, the physical momentum scales inversely with the scale factor,
$\mathbf{p}_{\rm ph} = \mathbf{p}/a$. 
This follows from the conservation of the comoving momentum 
$\mathbf{p}$, which is associated with the spatial translational Killing vectors 
$\partial_i$. In particular,
$p_i  = (\partial_i)_\mu m {\rm d}x^\mu/ {\rm d}\tau$.
The key difference between the two cases concerns the energy. For de Broglie–Proca photons, the physical energy, $E_{\rm dBP} =  \sqrt{\frac{\|\mathbf{p}\|^2}{a^2} + m^2}$,
is not conserved. GEM photons, by contrast, have a conserved quantity, 
$\omega_{\rm GEM}$, while their physical energy redshifts,
\begin{equation}
 E_{\rm GEM} = \frac{\omega_{\rm GEM}}{a}  = \frac{\sqrt{\|\mathbf{p}\|^2 +V^2}}{a}
\,.\qquad
\label{GEM photon dispersion: 2}
\end{equation}
This conserved quantity arises from the Weyl invariance of the classical action in 
$D=4$. In the de Broglie–Proca theory, Weyl invariance is broken by the mass term.

\medskip\noindent
{\bf Spatial correlations.} Here we compare correlations of 
GEM photons with those of de Broglie–Proca theory at large spatial separations. The vacuum propagator in the Weyl frame for the GEM photons is given 
in Eqs.~(\ref{Propagator: massive}) and~(\ref{final_propagator: vacuum part}) 
and that of the de Broglie–Proca theory~\cite{BarrosoManchaEtAl-2020},
\begin{align}
    i\left[_\nu \Delta_\alpha\right]_{\rm dBP}(x;x')
    &=\left(\eta_{\nu\alpha}-\frac{\partial_\nu \partial_\alpha}{(am)^2}\right)i\Delta_{am}(x;x')
+\frac{\partial_\nu\partial_\alpha}{(am)^2}i \Delta_{\sqrt{\xi}am}(x;x')
\,,
\label{vacuum propagator: Proca}
\end{align}
where the massive scalar propagators are generally of the form,
\begin{equation}
\!i\Delta_{M}(x;x') = \frac{M^{D-2}}{(2\pi)^\frac{D}{2}}
               \frac{K_{\frac{D-2}{2}}\Bigl(M\sqrt{\Delta x^2}\,\Bigr)}
               {\Bigl(M\sqrt{\Delta x^2}\,\Bigr)^\frac{D-2}{2}}
\,,\qquad \Bigl(M= am,\;M= \sqrt{\xi}am,\;{\rm or}\;  M= \sqrt{V^2}\,\Bigr)
\,.\qquad
\label{Propagator: massive 2}
\end{equation}
We need an asymptotic expansion for large separations, $z = M\sqrt{\Delta x^2}\rightarrow\infty$,  of this scalar propagator,
\begin{equation}
\!i\Delta_{M}(x;x') \sim {\rm e}^{-z} \sqrt{\frac{\pi}{2z^{D-1}}}
           \left[1+\frac{(D\!-\!1)(D\!-\!3)}{8z}
                +\mathcal{O}\biggl(\frac{1}{z^2}\biggr)\right]     
\,,\qquad \Bigl(z = M\sqrt{\Delta x^2}\rightarrow\infty\Bigr)
\,,
\label{asymptotic expansion: massive propagator}
\end{equation}
Using the propagator in~(\ref{asymptotic expansion: massive propagator}) and maintaining only the leading-order terms in the expansion in powers of $1/z$, one obtains,
\begin{eqnarray}
\!i[_\nu\Delta_\alpha](x;x')&\sim&
\biggl\{\eta_{\nu\alpha}\!+\!\frac{1-\xi}2\Bigl[\left(r_\nu+v_\nu\right) \left(r_\alpha-v_\alpha\right)mr
   -\bigl(\eta_{\nu\alpha}\!-\!r_\nu r_\alpha\bigr)\Bigr]
\biggr\}\frac{m^\frac{D-3}{2}{\rm e}^{-mr}}{2(2\pi r)^\frac{D-1}{2}}
\,,\quad\! \Bigl(m=\sqrt{V^2}\,\Bigr)
\,,\qquad
\label{vacuum propagator: nonlinear theory 2}
\end{eqnarray}
where we have introduced unit vectors $v^\nu = V^\nu/\sqrt{V^2}$ and
$r^\nu = \Delta x^\nu/\sqrt{\Delta x^2} \rightarrow \delta^\nu_i \hat r^i$
with $\hat r^i=\Delta x^i/r$ denoting the radial unit vector and $r=\|\Delta\mathbf{x}\|$. For the de Broglie-Proca propagator~(\ref{vacuum propagator: Proca}), we obtain:
\begin{eqnarray}
\!i[_\nu\Delta_\alpha](x;x')&\!\sim\!&
 \bigl(\eta_{\nu\alpha}- r_\nu r_\alpha\bigr) 
             \frac{(am)^\frac{D-3}{2}{\rm e}^{-amr}}{2(2\pi r)^\frac{D-1}{2}}
+\, \xi r_\nu r_\alpha
             \frac{(\sqrt{\xi}am)^\frac{D-3}{2}{\rm e}^{-\sqrt{\xi}amr}}{2(2\pi r)^\frac{D-1}{2}}
\,.\qquad
\label{vacuum propagator: Proca 2}
\end{eqnarray}
Comparing the asymptotic expansion in Eqs.~(\ref{vacuum propagator: nonlinear theory 2}) and~(\ref{vacuum propagator: Proca 2}), and focusing on the gauge-independent components with clear physical interpretation, we see that the most notable difference lies in the distance dependence of the correlations. In the Proca case, the correlations decay exponentially with the physical distance, $ar$, as $\propto {\rm e}^{-amr}$, whereas in GEM, they decay with the comoving distance, $r$, as $\propto {\rm e}^{-\sqrt{V^2}r}={\rm e}^{-\sqrt{\mathcal{V}^2}ar}$, implying that  the de Broglie-Proca correlations decay much faster at a fixed physical distance.

\medskip\noindent
\textbf{Quantum backreaction and the energy--momentum tensor.}
Adding the contributions in Eqs. (\ref{EMTVACUUMTOT}) and
(\ref{Tmn GEM thermal: spatial})--(\ref{Tmn GEM thermal: termporal})
yields the one-loop energy--momentum tensor for GEM,
\begin{align}
\left\langle T^*\!\left[\hat T_{\mu\nu}\right]\right\rangle_{\rm ren}^{\rm GEM}
=&
-\frac{\mathcal V^2}{32\pi^2}\Bigg\{\left(\mathcal V^2g_{\mu\nu}
-4V_\mu V_\nu\right)
\left[\ln\left(\frac{\mathcal V^2}{4\pi\mu^2}\right)+\gamma_E-\frac12\right]
-2V_\mu V_\nu\Bigg\}
\,.\quad
\label{Tmn GEM vacuum}\\
&\hskip -0.cm
-\frac{\eta_{\mu\nu}\!+\!4\delta_\mu^0\delta_\nu^0}{\pi^2\beta^4}
\mathcal J_B\Bigl(4,\beta\sqrt{V^2}\,\Bigr)
-
\frac{\delta_\mu^0\delta_\nu^0 \|\mathbf{V}\|^2
\!+\!\delta_\mu^i\delta_\nu^j V_iV_j}{\pi^2\beta^2}
\mathcal J_B\Bigl(2,\beta\sqrt{V^2}\,\Bigr)
\,.\quad
\label{Tmn GEM thermal}
\end{align}
This result can be compared with the corresponding expression for the
de Broglie--Proca field (see Ref.~\cite{BarrosoManchaEtAl-2020}),
\begin{align}
\left\langle T^*\Bigl[ {\hat{T}}_{\mu\nu}(x)\Bigr] \right\rangle_{{\text{ren}}}^{\rm dBP}
=& 
-\frac{3m^4}{64\pi^2}\left[\ln \left(\frac{m^2}{4\pi\mu^2}\right)+\gamma_E-\frac{5}{6}\right]g_{\mu\nu}
\nonumber\\
&
+\frac{1}{a^2} \Biggl\{-\frac{3}{2\pi^2\beta^4}
           \mathcal{J}_B(4,\beta am)\bigl(\eta_{\mu\nu}+4\delta_\mu^0\delta_\nu^0\bigr)
           -\frac{3(am)^2}{2\pi^2\beta^2}
           \mathcal{J}_B(2,\beta am)\delta_\mu^0\delta_\nu^0
   \Biggr\}
\,.\quad
\label{Tmn dBP thermal}
\end{align}
A comparison of the coefficients in Eqs.~(\ref{Tmn GEM vacuum})--(\ref{Tmn dBP thermal})
shows that GEM has two relativistic degrees of freedom, whereas the
de Broglie--Proca field has three. Furthermore, the one-form $V_\mu$ breaks the spatial rotational symmetry of the energy-momentum tensor, whereas no such breaking occurs in the de Broglie-Proca theory, where the only preferred frame is the rest frame of the cosmological fluid.

Only the final term in the GEM vacuum contribution in~(\ref{Tmn GEM vacuum})
contributes to the trace,
\begin{equation}
g^{\mu\nu}\left\langle T^*\!\left[\hat T_{\mu\nu}\right]\right\rangle_{\rm ren}^{\rm GEM}
= \frac{\mathcal V^4}{16\pi^2}
\,, 
\label{contribution to trace GEM}
\end{equation}
which can be traced back to the fact that Eq.~(\ref{Tmn: vacuum contribution: primitive expand}) is traceless in $D$ dimensions, whereas the counterterm contribution~(\ref{Tmunu_counterterm}) is traceless only in $D=4$. The subdominant contribution~(\ref{contribution to trace GEM}) scales as $1/a^4$, but it nevertheless breaks Weyl invariance at one loop. However, as argued above, it does not affect the equation of state at asymptotically late times, which remains that of radiation,
\begin{equation}
    w_{\rm GEM} = \frac{1}{3}
\,.\qquad
\label{eos: GEM}
\end{equation}
By contrast, both the vacuum and thermal contributions to the one-loop
energy--momentum tensor of the de Broglie--Proca theory break Weyl
invariance. The vacuum contribution behaves like a cosmological constant,
while the thermal contribution is that of a massive field with three
physical degrees of freedom. In the relativistic limit
($m\ll k_{\mathrm B}T/a$), the thermal contribution scales like
radiation, with $w_{\rm dBP,th}\simeq 1/3$. In the nonrelativistic
limit ($m\gg k_{\mathrm B}T/a$), it scales like nonrelativistic matter
(dust), with $w_{\rm dBP,th}\simeq 0$.

\section{Discussion and outlook}
\label{Discussion and outlook}

We study generalised electromagnetism (GEM), whose action is given in~(\ref{action GEM}). In section~\ref{The propagator} we expand this action to second order in perturbations $a_\mu$ around a background field $A_\mu$, and construct the propagator for the quantum fluctuations $\hat a_\mu$ in general covariant gauges. The propagator is constructed in cosmological spacetimes for the parity-even case in section~\ref{The parity even propagator}, for the parity-odd case in section~\ref{The parity odd propagator}, and for the general case in section~\ref{The general propagator}. The propagator is accurate at leading adiabatic order in powers of $\mathcal{H}^2/V^2$, where $\mathcal{H}$ is the conformal expansion rate and $V^2=\eta^{\mu\nu}V_\mu V_\nu>0$ is the Weyl-rescaled mass squared of the photon fluctuations, with $V_\mu = \frac12 \partial_\mu \ln \bigl(\partial \mathcal{L}/\partial \mathcal{F}\bigr)$ and $\partial_\nu V_\mu \simeq 0$. Here $\mathcal{L}$ denotes the GEM Lagrangian density and $\mathcal{F}$ the photon kinetic term. Our propagator is exact in $D=4$ dimensions in arbitrary cosmological spacetimes with flat spatial sections. A general feature of mass generation induced by vector condensates is that the mass squared, $\mathcal{V}^2 = g^{\mu\nu}V_\mu V_\nu$, scales as $1/a^2$ in an expanding universe. This contrasts with mass generation by a scalar field, as in the Brout-Englert-Higgs (BEH) mechanism, where the mass squared $m^2$ is constant in an expanding universe. The difference between the two mechanisms also shows up in observables such as the energy-momentum tensor. For example, for a spacelike one-form $V_\mu = \delta_\mu^i V_i$, the one-loop energy-momentum tensor breaks rotational invariance, whereas for a timelike one-form $V_\mu = \delta_\mu^0 V_0$ it breaks boost invariance.

The GEM propagator is an essential building block for perturbative quantum computations in cosmology. As a first step, we use it in section~\ref{One-loop energy-momentum tensor} to compute the one-loop energy-momentum tensor generated by vacuum and thermal fluctuations. Considered as part of the Universe's energy budget, this tensor backreacts on the expansion, changing its rate. 
Our analysis shows that both the vacuum and thermal contributions behave as radiation, with an approximate equation of state $w_{\rm GEM}\simeq 1/3$ that becomes exact at asymptotically late times in an expanding universe. A consequence of this observation is that GEM photons cannot be a viable dark matter candidate.
One way to distinguish GEM photons from other radiation components is that the one-form $V_\mu$ breaks the rotational invariance of the GEM energy-momentum tensor.
    
In section~\ref{Comparison with de Broglie-Proca theory} we compare the massive photons of the de Broglie-Proca (dBP) theory with the massive GEM photons. The first notable difference is in the dispersion relations. While GEM photons possess a conserved energy~(\ref{GEM photon dispersion: 2}), such that the physical energy scales as $E_{\rm GEM}\propto 1/a$, no such conserved quantity exists in the dBP theory. Second, the large-scale spatial correlations of the dBP theory decay exponentially at a fixed physical distance, whereas those of the GEM photons decay exponentially at a fixed comoving distance. Finally, comparing the one-loop energy-momentum tensors of the two theories reveals that the dBP theory has three physical degrees of freedom, whereas GEM theory has only two. Including the Faddeev-Popov ghost contributions was essential to obtain these results.
Moreover, while both the vacuum and thermal contributions to the GEM 
energy-momentum tensor scale as radiation, those of the dBP theory scale like ordinary massive particles: the vacuum contribution scales as a cosmological constant, while the thermal contribution scales as radiation in the relativistic limit
($w_{\rm dBP}\simeq 1/3$) and as nonrelativistic matter in 
the nonrelativistic limit ($w_{\rm dBP}\simeq 0$).

The propagator constructed in this work can be used in various cosmological applications. First, one can couple GEM to standard model particles by assuming that they carry a GEM charge, which may, but need not, be the electromagnetic charge. Second, by expanding the GEM action to higher order in the perturbations, one can study GEM self-interactions and the corresponding quantum loops, which are absent in standard electromagnetism. Such studies could provide powerful tests of GEM. Finally, one can study interactions between GEM photons and gravitons, both classically and quantum mechanically. Of particular interest is whether GEM photons can source gravitational waves of observable strength.

\section*{Acknowledgements}
\label{Acknowledgements}

AD acknowledges funding from ANR-DFG (Agence Nationale de la Recherche - Deutsche Forschungsgemeinschaft)
for GMT (Generalised Maxwellian Theories ANR-22-CE92-0028-01). Y.E.D. acknowledges support from TÜBİTAK (2224-D program). T.P. was funded by the NWA ORC programme Emergence at All Scales, 
NWA.1630.23.007, grant ID (DOI)\\ https://doi.org/10.61686/WBHEU44297
and by the NWO grant The Magnetic Universe, \\ OCENW.XL.23.147,
grant ID (DOI) https://doi.org/10.61686/ZDGZL85263.

\bibliography{GNLED_references}

@article{Andrianov:1998ay,
    author = "Andrianov, Alexander A. and Soldati, R. and Sorbo, L.",
    title = "{Dynamical Lorentz symmetry breaking from (3+1) Axion-Wess-Zumino model}",
    eprint = "arXiv:hep-th/9806220",
    archivePrefix = "",
    reportNumber = "DFUB-98-12",
    doi = "10.1103/PhysRevD.59.025002",
    journal = "Phys. Rev. D",
    volume = "59",
    pages = "025002",
    year = "1999"
}

@article{Adam:2001ma,
    author = "Adam, C. and Klinkhamer, Frans R.",
    title = "{Causality and CPT violation from an Abelian Chern-Simons like term}",
    eprint = "arXiv:hep-ph/0101087",
    archivePrefix = "",
    reportNumber = "KA-TP-24-2000",
    doi = "10.1016/S0550-3213(01)00161-4",
    journal = "Nucl. Phys. B",
    volume = "607",
    pages = "247--267",
    year = "2001"
}

@article{BaetaScarpelli:2003yd,
    author = "Baeta Scarpelli, A. P. and Belich, H. and Boldo, J. L. and Helayel-Neto, J. A.",
    title = "{Aspects of causality and unitarity and comments on vortexlike configurations in an abelian model with a Lorentz breaking term}",
    eprint="{arXiv:hep-th/0204232}",
    reportNumber = "CBPF-NF-035-03",
    doi = "10.1103/PhysRevD.67.085021",
    journal = "Phys. Rev. D",
    volume = "67",
    pages = "085021",
    year = "2003"
}

@book{deBroglie-1934,
  author = {de Broglie, L.},
  title = {Une nouvelle conception de la lumi\`ere},
  publisher = {Hermann},
  address = {Paris},
  year = {1934}
}

@article{DibEtAl-2025,
  author = {Dib, A. and Helay\"el-Neto, J. A. and Spallicci, A. D. A. M.},
  title = {{Generalised non-linear electrodynamics: classical picture and effective mass generation}},
  journal = {Eur. Phys. J. C},
  volume = {86},
  pages = {83},
  year = {2026},
  doi = {10.1140/epjc/s10052-026-15308-9},
  eprint = {arXiv:hep-ph/2507.05277},
  archivePrefix = {}
}

@article{DibEtAl-2026,
  author = {Dib, A. and Helay\"el-Neto, J. A. and Prokopec, T. and Spallicci, A. D. A. M. and Temmam, Y.},
  title = {{Dispersion relation, propagation features and canonical gauge structure of GNLED}},
journal = {},
  pages = {},
  doi = { },
  year = {2026},
  eprint = {arXiv:hep-th/2609.39470},
  archivePrefix = {}
}

@article{DomazetEtAl-2024,
  author = {Domazet, S. and Glavan, D. and Prokopec, T.},
  title = {Photon propagator for inflation in the general covariant gauge},
  journal = {JHEP},
  volume = {2024},
  number = {07},
  year = {2024},
  pages = {103},
  doi = {10.1007/JHEP07(2024)103},
  eprint = {arXiv:hep-th/2405.00226},
  archivePrefix = {}
}

@article{Dvali:2005nt,
    author = "Dvali, Gia and Papucci, Michele and Schwartz, Matthew D.",
    title = "{Infrared Lorentz violation and slowly instantaneous electricity}",
    eprint = "arXiv:hep-th/0501157",
    archivePrefix = "",
    reportNumber = "UCB-PTH-05-02",
    doi = "10.1103/PhysRevLett.94.191602",
    journal = "Phys. Rev. Lett.",
    volume = "94",
    pages = "191602",
    year = "2005"
}

@article{ProkopecEtAl-2002,
  author = {Prokopec, T. and T\"ornkvist, O. and Woodard, R. P.},
  title = {{Photon mass from inflation}},
  journal = {Phys. Rev. Lett.},
  volume = {89},
  pages = {101301},
  year = {2002},
  doi = {10.1103/PhysRevLett.89.101301},
  eprint = {arXiv:astro-ph/0205331},
  archivePrefix = {},
  primaryClass = {}
}

@article{Prokopec:2002uw,
    author = "Prokopec, T. and Tornkvist, O. and Woodard, R. P.",
    title = "{{One loop vacuum polarization in a locally de Sitter background}}",
    eprint = "arXiv:gr-qc/0205130",
    archivePrefix = "",
    reportNumber = "UFIFT-HEP-02-15, HD-THEP-02-13, IMPERIAL-TP-1-02-22",
    doi = "10.1016/S0003-4916(03)00004-6",
    journal = "Annals Phys.",
    volume = "303",
    pages = "251--274",
    year = "2003"
}

@article{Prokopec:2003tm,
    author = "Prokopec, Tomislav and Puchwein, Ewald",
    title = "{{Photon mass generation during inflation: de Sitter invariant case}}",
    eprint = "arXiv:astro-ph/0312274",
    archivePrefix = "",
    reportNumber = "HD-THEP-03-54",
    doi = "10.1088/1475-7516/2004/04/007",
    journal = "JCAP",
    volume = "04",
    pages = "007",
    year = "2004"
}

@article{Prokopec:2007ak,
    author = "Prokopec, T. and Tsamis, N. C. and Woodard, R. P.",
    title = "{Stochastic Inflationary Scalar Electrodynamics}",
    eprint = "arXiv:gr-qc/0707.0847",
    archivePrefix = "",
    primaryClass = "",
    reportNumber = "SPIN-07-21, ITP-UU-07-31, CRETE-06-13, UFIFT-QG-06-05",
    doi = "10.1016/j.aop.2007.08.008",
    journal = "Annals Phys.",
    volume = "323",
    pages = "1324--1360",
    year = "2008"
}

@article{GrahamEtAl-2015,
  author = {Graham, P. W. and Mardon, J. and Rajendran, S.},
  title = {Vector dark matter from inflationary fluctuations},
  journal = {Phys. Rev. D},
  volume = {93},
  pages = {103520},
  year = {2016},
  doi = {10.1103/PhysRevD.93.103520},
  eprint = {arXiv:hep-ph/1504.02102},
  archivePrefix = {}
}

@article{OzsoyEtAl-2023,
  author = {\"Ozsoy, O. and Tasinato, G.},
  title = {Vector dark matter, inflation and non-minimal couplings with gravity},
  journal = {JCAP},
  volume = {2024},
  number = {06},
  year = {2024},
  pages = {003},
  doi = {10.1088/1475-7516/2024/06/003},
  eprint = {arXiv:astro-ph.CO/2310.03862},
  archivePrefix = {}
}

@article{LysenkoEtAl-2025,
  author = {Lysenko, A. V. and Sobol, O. O. and Vilchinskii, S. I.},
  title = {Vector dark matter production during inflation in the gradient-expansion formalism},
  journal = {Phys. Rev. D},
  volume = {113},
  pages = {063525},
  year = {2026},
  doi = {10.1103/lpph-hrdr},
  eprint = {arXiv:hep-ph/2509.24963},
  archivePrefix = {}
}

@article{NovelloEtAl-2003,
  author = {Novello, M. and Perez Bergliaffa, S. E. and Salim, J.},
  title = {Nonlinear electrodynamics and the acceleration of the Universe},
  journal = {Phys. Rev. D},
  volume = {69},
  pages = {127301},
  year = {2004},
  doi = {10.1103/PhysRevD.69.127301},
  eprint = {arXiv:astro-ph/0312093},
  archivePrefix = {},
  primaryClass = {astro-ph}
}

@article{MalafarinaEtAl-2025,
  author = {Malafarina, D. and Chakrabarty, H. and Musco, I.},
  title = {How to obtain slow roll inflation driven by nonlinear electrodynamics},
  journal = {Phys. Rev. D},
  volume = {112},
  pages = {L121304},
  year = {2025},
  doi = {10.1103/3rvf-8t9z},
  eprint = {arXiv:gr-qc/2503.19679},
  archivePrefix = {}
}

@article{Proca-1936,
  author = {Proca, A.},
  title = {Sur la th\'eorie ondulatoire des \'electrons positifs et n\'egatifs},
  journal = {J. Phys. Radium},
  volume = {7},
  pages = {347},
  year = {1936},
  doi = {10.1051/jphysrad:0193600708034700}
}

@article{Glavan-2022,
  author = {Glavan, D.},
  title = {Photon quantization in cosmological spaces},
  journal = {Phys. Rev. D},
  volume = {109},
  pages = {085014},
  year = {2024},
  doi = {10.1103/PhysRevD.109.085014},
  eprint = {arXiv:hep-th/2212.13975},
  archivePrefix = {}
}

@article{Glavan-2025,
  author = {Glavan, D.},
  title = {Two simple photon gauges in inflation},
  journal = {JHEP},
  volume = {2025},
  number = {06},
  year = {2025},
  pages = {162},
  doi = {10.1007/JHEP06(2025)162},
  eprint = {arXiv:gr-qc/2503.12630},
  archivePrefix = {}
}

@article{Tsamis:2006gj,
    author = "Tsamis, N. C. and Woodard, R. P.",
    title = "{A Maximally symmetric vector propagator}",
    eprint = "arXiv:gr-qc/0608069",
    archivePrefix = "",
    reportNumber = "CRETE-06-11, UFIFT-QG-06-08",
    doi = "10.1063/1.2738361",
    journal = "J. Math. Phys.",
    volume = "48",
    pages = "052306",
    year = "2007"
}

@article{Glavan:2020zne,
    author = "Glavan, Dra{\v{z}}en and Marunovi{\'c}, Anja and Prokopec, Tomislav and Zahraee, Zahra",
    title = "{Abelian Higgs model in power-law inflation: the propagators in the unitary gauge}",
    eprint = "arXiv:gr-qc/2005.05435",
    archivePrefix = "",
    primaryClass = "",
    reportNumber = "CP3-20-03",
    doi = "10.1007/JHEP09(2020)165",
    journal = "JHEP",
    volume = "09",
    pages = "165",
    year = "2020"
}

@article{Glavan:2022nrd,
    author = "Glavan, Dra{\v{z}}en and Prokopec, Tomislav",
    title = "{Even the photon propagator must break de Sitter symmetry}",
    eprint = "arXiv:hep-th/2212.13997",
    archivePrefix = "",
    primaryClass = "",
    doi = "10.1016/j.physletb.2023.137928",
    journal = "Phys. Lett. B",
    volume = "841",
    pages = "137928",
    year = "2023"
}

@article{Glavan:2022dwb,
    author = "Glavan, Dra{\v{z}}en and Prokopec, Tomislav",
    title = "{Photon propagator in de Sitter space in the general covariant gauge}",
    eprint = "arXiv:gr-qc/2212.13982",
    archivePrefix = "",
    primaryClass = "",
    doi = "10.1007/JHEP05(2023)126",
    journal = "JHEP",
    volume = "05",
    pages = "126",
    year = "2023"
}

@article{BarrosoManchaEtAl-2020,
  author = {Barroso Mancha, M. and Prokopec, T. and \'{S}wie\.{z}ewska, B.},
  title = {{Field-theoretic derivation of bubble-wall force}},
  journal = {JHEP},
  volume = {2021},
  number = {01},
  year = {2021},
  pages = {070},
  doi = {10.1007/JHEP01(2021)070},
  eprint = {arXiv:hep-th/2005.10875},
  archivePrefix = {}
}

@article{SpallicciEtAl-2024,
  author = {Spallicci, A. D. A. M. and Dib, A. and Helay\"el-Neto, J. A.},
  title = {{Photon frequency variation in non-linear electro-magnetism}},
  journal = {Phys. Lett. B},
  volume = {855},
  pages = {138773},
  year = {2024},
  doi = {10.1016/j.physletb.2024.138773},
  eprint = {arXiv:hep-ph/2404.18951},
  archivePrefix = {}
}

\end{document}